\documentclass[
reprint,
amsmath,amssymb,
superscriptaddress,
prl,
]{revtex4-2}

\usepackage[utf8]{inputenc}
\usepackage{amsmath}
\usepackage{amssymb}
\usepackage{braket}
\usepackage{xcolor}
\usepackage{graphicx}
\usepackage{url}
\usepackage{bbold}
\usepackage{dsfont}
\usepackage{orcidlink}

\makeatletter
\def\maketitle{
\@author@finish
\title@column\titleblock@produce
\suppressfloats[t]}
\makeatother

\usepackage{tabularray}
\UseTblrLibrary{booktabs, siunitx, varwidth}

\newcommand{\ketbra}[2]{\ensuremath{\ket{#1}\bra{#2}}}

\newcommand{\ketbrasing}[1]{\ketbra{#1}{#1}}
\newcommand{\ketz}{\ensuremath{\ket{0}}}
\newcommand{\keto}{\ensuremath{\ket{1}}}
\newcommand{\pvec}{\mathbf{p}}
\newcommand{\qvec}{\mathbf{q}}
\newcommand{\thincolon}{,}
\newcommand{\pqvecketbra}{\ketbrasing{\pvec\thincolon\qvec}}
\newcommand{\OmegaPQ}{\Omega_{\pvec\qvec}}
\newcommand{\OmegaPiQj}{\Omega_{p_iq_j}}
\newcommand{\id}{\ensuremath{\mathds{1}}}

\newcommand{\subNM}{_{\nu,\mu}}
\newcommand{\subXC}{_{\xi,\chi}}
\newcommand{\sumNMXC}{\sum_{\nu,\mu,\xi,\chi}}
\newcommand{\ketbraNMXC}{\ketbra{\nu\thincolon\mu}{\xi\thincolon\chi}}
\newcommand{\OmegaNM}{\ensuremath{\Omega\subNM}}
\newcommand{\dd}{\mathop{}\!\mathrm{d}}
\newcommand{\GateFont}[1]{\ensuremath{\mathtt{#1}}}
\newcommand{\CNot}{\GateFont{CNOT}}

\newcommand{\Hz}{\ \unit{\hertz}}
\newcommand{\kHz}{\ \unit{\kilo\hertz}}
\newcommand{\MHz}{\ \unit{\mega\hertz}}
\newcommand{\GHz}{\ \unit{\giga\hertz}}

\newcommand{\nm}{\ \unit{\nano\meter}}

\newcommand{\ms}{\ \unit{\milli\second}}
\newcommand{\us}{\ \unit{\micro\second}}
\DeclareSIUnit{\gauss}{\text{G}}
\newcommand{\Gauss}{\ \unit{\gauss}}
\newcommand{\mG}{\ \unit{\milli\gauss}}
\newcommand{\rad}{\ \unit{\radian}}
\newcommand{\radpersec}{\ \unit{\radian\per\second}}
\DeclareSIUnit{\quantum}{\ensuremath{\mathrm{q}}}

\newcommand{\Ba}{\ensuremath{^{137}\mathrm{Ba}^+}}

\newcommand{\BaNoIsotope}{\ensuremath{\mathrm{Ba}^+}}
\newcommand{\metastable}{\ensuremath{D_{5/2}}}
\newcommand{\ground}{\ensuremath{S_{1/2}}}
\newcommand{\Ponehalf}{\ensuremath{P_{1/2}}}
\newcommand{\Pthreehalf}{\ensuremath{P_{3/2}}}
\newcommand{\Dthreehalf}{\ensuremath{D_{3/2}}}

\newcommand{\AtomicStateMeta}[2]{\ensuremath{\ket{\metastable,F=#1, m=#2}}}

\newcommand{\AtomicStateReducedMeta}[2]{\ensuremath{\ket{\metastable,#1, #2}}}
\newcommand{\AtomicStateReducedGround}[2]{\ensuremath{\ket{\ground,#1, #2}}}
\newcommand{\MetaFTwoZero}{\AtomicStateReducedMeta{2}{0}}
\newcommand{\MetaFOneZero}{\AtomicStateReducedMeta{1}{0}}
\newcommand{\GroundFTwoZero}{\AtomicStateReducedGround{2}{0}}
\newcommand{\GroundFOneZero}{\AtomicStateReducedGround{1}{0}}

\newcommand{\mth}{\ensuremath{^{\mathrm{th}}}}

\makeatletter
\providecommand \@ifxundefined [1]{%
 \@ifx{#1\undefined}
}%
\providecommand \@ifnum [1]{%
 \ifnum #1\expandafter \@firstoftwo
 \else \expandafter \@secondoftwo
 \fi
}%
\providecommand \@ifx [1]{%
 \ifx #1\expandafter \@firstoftwo
 \else \expandafter \@secondoftwo
 \fi
}%
\providecommand \natexlab [1]{#1}%
\providecommand \bibnamefont  [1]{#1}%
\providecommand \bibfnamefont [1]{#1}%
\providecommand \citenamefont [1]{#1}%
\providecommand \href@noop [0]{\@secondoftwo}%
\providecommand \href [0]{\begingroup \@sanitize@url \@href}%
\providecommand \@href[1]{\@@startlink{#1}\@@href}%
\providecommand \@@href[1]{\endgroup#1\@@endlink}%
\providecommand \@sanitize@url [0]{\catcode `\\12\catcode `\$12\catcode
  `\&12\catcode `\#12\catcode `\^12\catcode `\_12\catcode `\%12\relax}%
\providecommand \@@startlink[1]{}%
\providecommand \@@endlink[0]{}%
\providecommand \url  [0]{\begingroup\@sanitize@url \@url }%
\providecommand \@url [1]{\endgroup\@href {#1}{\urlprefix }}%
\providecommand \urlprefix  [0]{URL }%
\providecommand \selectlanguage [0]{\@gobble}%
\providecommand \bibinfo  [0]{\@secondoftwo}%
\providecommand \bibfield  [0]{\@secondoftwo}%
\providecommand \BibitemOpen [0]{}%
\providecommand \BibitemShut  [1]{\csname bibitem#1\endcsname}%

\newcommand{\LastLineBibSetup}{%
\let\auto@bib@innerbib\@empty
}

\makeatother
\usepackage{expl3}
\usepackage{xparse}

\ExplSyntaxOn

\seq_new:N \g_sm_main_order_seq
\prop_new:N \g_sm_entries_prop

\NewDocumentCommand{\mainbibitem}{o m}
{
    \seq_gput_right:Nn \g_sm_main_order_seq {#2}
    \IfNoValueTF{#1}
        {\bibitem{#2}}
        {\bibitem[#1]{#2}}
}

\NewDocumentCommand{\smbibitem}{o m}
{
    \sm_capture_entry:nw {#2}
}

\cs_new_protected:Npn
    \sm_capture_entry:nw #1#2\BibitemShut#3
{
    \prop_gput:Nnn \g_sm_entries_prop {#1}
    {
        #2\BibitemShut{#3}
    }
}

\NewDocumentCommand{\printsmbibliography}{}
{
    
}

\ExplSyntaxOff

\makeatletter

\newcommand{\SMcitationlinks}{%
    \renewcommand{\hyper@natlinkstart}[1]{%
        \hyper@linkstart{cite}{SMcite.##1}%
    }%
    \renewcommand{\hyper@natlinkend}{%
        \hyper@linkend
    }%
}

\makeatother

\newcommand{\FigPath}{figures}

\begin{document}
\title{Native two-qubit gates between ions hosting multiple qubits}
\author{Andres Vazquez-Brennan\,\orcidlink{0009-0004-2660-3771}}
\email{andres.vazquezbrennan@physics.ox.ac.uk}
\author{Sophie M. Decoppet\,\orcidlink{0009-0004-0116-4039}}
\author{Jamie D. Leppard\,\orcidlink{0000-0002-8831-4869}}
\author{William R. Cutler\,\orcidlink{0009-0003-4900-0853}}
\author{David P. Nadlinger\,\orcidlink{0000-0003-0219-274X}}
\affiliation{Department of Physics, University of Oxford,
Clarendon Laboratories, Parks Road, Oxford OX1 3PU, United Kingdom}
\author{Christopher J. Ballance\,\orcidlink{0000-0002-9654-9510}}
\affiliation{Department of Physics, University of Oxford,
Clarendon Laboratories, Parks Road, Oxford OX1 3PU, United Kingdom}
\affiliation{Oxford Ionics (an IonQ company), Oxford, OX5 1PF, United Kingdom}
\date{\today}

\begin{abstract}
    Multiple qubits can be stored in a single ion by using more than two
    atomic states. However, implementing two-qubit gates across different ions
    is non-trivial, since most gate mechanisms generally affect all qubits stored
    in them. We propose a scheme that uses
    a light-shift interaction to directly drive $ZZ$ gates on qubits in different
    ions without disturbing the spectator qubits. The only requirement is that
    the light-shifts on the atomic states follow a specific structure, which
    can be realized by a particular choice of the states and the polarization
    of the gate lasers. Useful multi-qubit gates can also be synthesized with
    additional single-ion gates. We demonstrate this scheme using two trapped \Ba\ ions
    hosting two qubits each. Two- and four-qubit Greenberger-Horne-Zeilinger
    states are generated by applying $Z\id Z\id$, $\id Z\id Z$, and $ZZZZ$ gates,
    with fidelities of $0.912(7)$, $0.919(6)$, and $0.918(7)$ respectively.
\end{abstract}

\maketitle
%
Most quantum computers consist of a register of information carriers (trapped ions,
superconducting resonant circuits, neutral atoms, etc.) that each store a single
two-level qubit. However, multi-level systems that employ more than two states per
carrier
\cite{wang_qudits_2020,kiktenko_colloquium_2025,lanyon_simplifying_2009,%
debry_error_2026,debry_error-tolerant_2026,shi_efficient_2026,nikolaeva_scalable_2025,goss_extending_2024,%
brock_quantum_2025,yu_schrodinger_2025,lindon_complete_2023,%
ahmed_coherent_2025,chu_scalable_2023,li_beating_2026,brinster_robust_2026}
use the device's physical resources more efficiently. This allows algorithms to
use fewer two-carrier gates in favor of lower-error single-carrier gates
\cite{ringbauer_universal_2022,meth_simulating_2025}
(implemented similarly to traditional two-qubit and single-qubit gates respectively).

Multi-level systems typically store a single qudit per carrier to compute in base
$d$ instead of binary. Control of single qudits of dimension $25$ \cite{low_quantum_2026} and
$32$ \cite{imany_high-dimensional_2019} has been demonstrated, as well as two-qudit
entanglement \cite{hrmo_native_2023,aksenov_realizing_2023,goss_high-fidelity_2022,fischer_universal_2023,chi_programmable_2022}. 
These are well-suited to calculations with natively $d$-valued variables such as
lattice-gauge theory simulations \cite{meth_simulating_2025,john_non-abelian_2026}
or quantum chemistry \cite{macdonell_analog_2021}.
However, for general problems that are agnostic to the computational base
\cite{wang_qudits_2020}, base-$2$ qubits may be preferred for practical reasons.
For example, circuit optimization and compilation is much more mature for qubits
\cite{li_tackling_2019,maslov_basic_2017,ruiz_quantum_2025,karuppasamy_comprehensive_2025,rattacaso_quantum_2026,upadhyay_shuttle-efficient_2022}
than for qudits \cite{mato_compilation_2023,nikolaeva_efficient_2024}, which can
lead to shallower circuits and fewer errors. Qubits are also more
familiar than qudits for the majority of researchers in quantum
information processing \cite{Nielsen_Chuang_2010}, making them more intuitive and
easier to work with.

\begin{figure*}[t]
    \centering
    \includegraphics{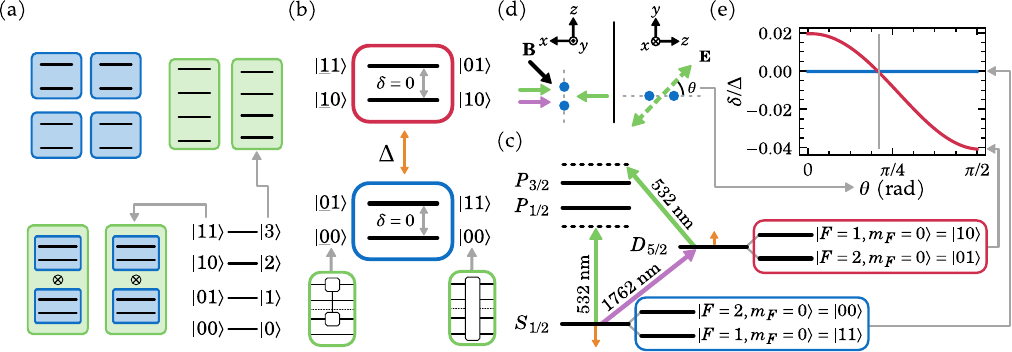}
    \caption[Figure 1]{(a) Three ways to store a $16$-dimensional Hilbert space:
    using four monoqubits (top left), two four-dimensional qudits (top right) and two
    $2$-polyqubits (bottom left). While the qudits and polyqubits are both four-level
    systems, they differ in how the four states are labelled and logically interpreted
    (bottom right). In the polyqubit, the four states are the basis states of two
    qubits. (b) Desired two-beam light-shift (TBLS) structure for $2$-polyqubits. The four states
    separate into pairs that experience the same TBLS, so that their center-of-mass
    energies are shifted by $\Delta$ from each other, but there is no differential shift
    $\delta$ within each pair. The arrangement
    of the polyqubit states over the atomic states governs which computational gate
    is implemented, as indicated by the circuit diagrams (the dashed line
    separates the qubits in each ion). If the left arrangement is used in both
    ions, in which the states are split according
    to the state of the leftmost qubit (underlined), a $ZZ$ gate
    between this qubit in each ion is implemented. If the right arrangement is used,
    in which the states are split by their parity, a four-qubit $ZZZZ$ gate is applied.
    (c) Atomic structure of \Ba, whose nuclear spin is $I=3/2$. A narrow-linewidth $1762\nm$ beam (purple) drives single-ion
    gates via quadrupole transitions, and $532\nm$ beams (green) that are off-resonant
    from the dipole-allowed transitions to the $P$ levels induce light-shifts on the \ground\ and \metastable\
    level (orange arrows). The LSs on each level are in opposite directions, ensuring that the
    centre-of-mass shift $\Delta$ is always non-zero. The rectangles show the four atomic
    states $\ket{F,m_F}$ that store the polyqubit, and the computational states
    they encode. (d) Left: top-down view
    of the ion chain (blue), showing the beam geometry and magnetic field $\mathbf{B}$.
    All beams illuminate both ions. Right:
    side-on view, showing the E-field vectors $\mathbf{E}$ of the two counter-propagating $532\nm$
    beams with a dashed green line. These are linearly polarized and parallel to each other.
    (e) Simulated differential TBLS $\delta$ in the \ground\ (blue) and \metastable\ (red)
    pairs of states (normalized to the center-of-mass shift $\Delta$) at the quantization
    field of $\sim3.38\Gauss$ used in experiments. The vertical gray line marks the
    polarization angle at which the differential TBLS on the \metastable\
    pair vanishes, which is $35.3^\circ$ (the differential shift on the \ground\ pair is always
    negligible).}\label{fig_1}
\end{figure*}

It is thus desirable to use multi-level hardware while maintaining qubit-based computation, which can be done
by storing $2n$ qubits in a $2^n$-dimensional carrier (a single error-corrected logical qubit can
also be stored in one carrier \cite{debry_error_2026,debry_error-tolerant_2026}). As shown in Figure \ref{fig_1}(a),
each state in the carrier is labeled with an $n$-bit
string $\ket{q_{n-1}...q_1q_0},\ q_i\in\{0,1\}$ (which we will also write as
a vector $\ket{\qvec}$), instead of with a decimal number.
These states span the Hilbert space of $n$ qubits, hosted within a single carrier. We refer
to this as an \textit{$n$-polyqubit} \cite{campbell_polyqubit_2022} (the term
\textit{virtual qubits} is also used in the literature
\cite{shivam_utility_2024,shi_efficient_2026,kessel_implementation_2002,nikolaeva_efficient_2024,kiktenko_colloquium_2025,cao_emulating_2024}),
while a carrier hosting a single qubit is termed a \textit{monoqubit}. Universal
control of a single polyqubit \cite{footnote_1} has been demonstrated in trapped ion
\cite{bian_architecture_2026,shi_efficient_2026,low_quantum_2026,dutta_quantum_2026},
superconducting \cite{cao_emulating_2024,svetitsky_hidden_2014,dong_simulation_2022}
and NMR platforms \cite{kessel_multiqubit_1999,gun_construction_2013}.

An advantage of such systems is that hardware-native operations acting on $m$ $n$-polyqubits are
generally $(m\times n)$-qubit gates. Thus, some two-qubit gates are implemented
within a single carrier, akin to single-qubit gates in monoqubits;
and two-carrier operations can act on $2n$ qubits instead of $2$, generating
gates that are expensive in monoqubit systems \cite{maslov_basic_2017,he_decompositions_2017}.
However, to retain compatibility with current compilers and optimizers
\cite{karuppasamy_comprehensive_2025,javadi-abhari_quantum_2024}
a true two-qubit gate between polyqubits is also needed.
These can be constructed from sequences of two-carrier operations
\cite{shivam_utility_2024,nikolaeva_efficient_2024,kamenskikh_analysis_2026}, such as
M{\o}lmer-S{\o}rensen (MS) \cite{sorensen_quantum_1999,hughes_trapped-ion_2025}
or light-shift (LS) \cite{leibfried_experimental_2003,sawyer_wavelength-insensitive_2021,clark_high-fidelity_2021}
operations in trapped ions. Such constructions have the disadvantage of needing
multiple error-prone two-carrier operations. Alternatively, hardware-native
operations could be modified to directly act on only $2$ qubits instead of $2n$, although
current proposals in trapped ion \cite{campbell_polyqubit_2022} and neutral atom
platforms \cite{jia_architecture_2024} require a significant increase in experimental
complexity. To the authors' knowledge, two-qubit gates across polyqubits
have not previously been demonstrated. 

We propose and experimentally demonstrate a native two-qubit gate across polyqubits
stored in trapped ions, using an LS mechanism
\cite{sawyer_wavelength-insensitive_2021,clark_high-fidelity_2021}. This mechanism
has been used to demonstrate genuine qudit entanglement \cite{hrmo_native_2023},
but it has been less studied in the context of polyqubits since it generally acts
on all qubits simultaneously \cite{kamenskikh_analysis_2026}.
We show that the operation reduces to a two-qubit gate when the LSs on the states follow a
specific structure, shown in Figure \ref{fig_1}(b). Furthermore, additional single-carrier gates can be used to synthesize
useful multi-qubit gates. This LS structure can be realized with atomic states found
in species with hyperfine structure and the correct polarization of the gate
lasers. We demonstrate this gate scheme using two \Ba\ ions that host two qubits each.

%

An LS gate is implemented using a pair of beams that are
off-resonant from a dipole-allowed transition. This applies periodic state-dependent forces
(SDFs) on a pair of ions in a chain, whose magnitude (and phase) depends on their atomic states. These forces stem from
LSs due to a simultaneous interaction with both beams. We refer to these as
two-beam LSs (TBLSs) as opposed to single-beam LSs (SBLSs) which arise from the
interaction with each beam independently. If the detuning $\omega_{\mathrm{SDF}}$ between the
frequency of a motional mode and the beat-note frequency of the beams is
small, the SDF will excite the mode, coupling the atomic state of both ions to their motion
\cite{kamenskikh_analysis_2026,sawyer_wavelength-insensitive_2021,leibfried_experimental_2003}.
Applying the force for a duration  $\tau=2\pi/\omega_{\mathrm{SDF}}$ (or integer
multiples of it) disentangles the atomic and motional states, leaving
entanglement between the atomic states only \cite{ballance_high-fidelity_2017}.

Labelling the $n$-polyqubit states in each ion by $\ket{\pvec}$ and
$\ket{\qvec}$, the Hamiltonian
in the interaction frame with respect to the
motional and atomic states is given by
\begin{equation}\label{eq:gen_ls_ham}
    \hat{H} = i \frac{\hbar}{2} \left(
        \sum_{\pvec,\qvec} \OmegaPQ \pqvecketbra
        \right) e^{-i\omega_{\mathrm{SDF}} t} \hat{a} + h.c.
\end{equation}
where $\hat{a}$ is the mode's annihilation operator and $\OmegaPQ$ is the SDF Rabi frequency
of $\ket{\pvec,\qvec}$, which depends on the TBLS on $\ket{\pvec}$ and $\ket{\qvec}$.
We now assume that the two beams have the same intensity,
phase, and polarization vector at each ion; and that they are counter-propagating
perpendicular to the ion chain at an angle $\gamma$ to the motional mode axis
(see Supplemental Material \cite{supp} for general beam geometries). Then
$\OmegaPQ=\eta \cos\gamma (\Delta\omega_{\pvec}\xi_1+\Delta\omega_{\qvec}\xi_2)$
where $\Delta\omega_{\pvec(\qvec)}$ is the TBLS on $\ket{\pvec(\qvec)}$,
the $\xi_i$ are the coefficients of the mode participation vector for each ion and $\eta$ is the
Lamb-Dicke parameter.

If the TBLSs are arbitrary (and thus so are the SDF Rabi frequencies), the
unitary generated by \eqref{eq:gen_ls_ham} will act on all qubits in the ions \cite{kamenskikh_analysis_2026}.
However, if they have the correct form, an interaction involving
only the $i\mth$ qubit in one ion and the $j\mth$ qubit in the other (the \textit{target} qubits)
is generated. This occurs when the TBLSs on the states in each ion depend only on the target qubit
as shown in Figure \ref{fig_1}(b), in which case so do the SDF Rabi frequencies $\OmegaPQ=\OmegaPiQj$.
Then, the Hamiltonian \eqref{eq:gen_ls_ham} becomes
\begin{equation}\label{eq:partitioned_ls_ham}
    \hat{H} = i \frac{\hbar}{2}\left(\tilde{\id}\otimes
    \sum_{p_i,q_j}\OmegaPiQj\ketbrasing{p_i\thincolon q_j}\right)\, e^{-i\omega_{\mathrm{SDF}} t} \hat{a} + h.c.
\end{equation}
where $\tilde{\id}$ is the identity over all spectator qubits.
After a duration $K\tau$ for integer $K$, a $ZZ(\Theta)= \cos(\frac{\Theta}{2}) \id \otimes \id -
i \sin(\frac{\Theta}{2}) \hat{\sigma}_{z}\otimes \hat{\sigma}_{z}$ gate is applied to the target qubits
(up to single-ion gates that can be echoed out) where $\Theta$ depends on the
$\Omega_{p_i q_j}$ and $K\tau$. The spectator qubits are left untouched.
Additionally, the gate duration is identical to the equivalent
monoqubit gate with the same SDF Rabi frequencies, and any gate angle $\Theta$
can be trivially applied by changing the laser power or gate duration. 

Exotic $m$-qubit $Z^{\otimes m}(\Theta)=\cos(\frac{\Theta}{2})
\id^{\otimes m} - i \sin(\frac{\Theta}{2})\hat{\sigma}_z^{\otimes m}$ gates can also be implemented
with the same mechanism by changing the arrangement of the computational states
over the atomic states. For example, as shown
in Figure \ref{fig_1}(b), a $Z^{\otimes 2n}$ gate involving all qubits in two
$n$-polyqubits can be implemented by arranging the states according
to their parity. The state arrangement can be changed on the fly using only
single-ion gates (see End Matter).

\begin{figure}[t]
    \centering
    \includegraphics{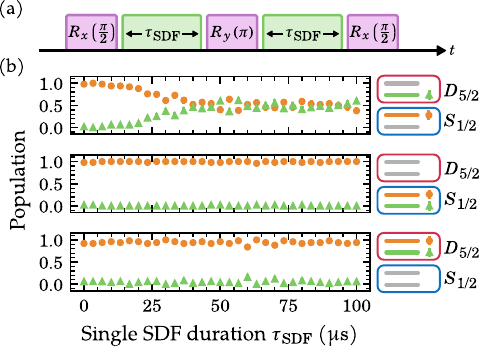}
    \caption[Figure 2]{(a) Experimental sequence to measure the state-dependent force (SDF) on a pair
    of states. Narrow purple boxes represent a sequence of $1762\nm$ pulses that
    implement the written gate on the pair of states, and wide green boxes represent
    the $532\nm$ pulses that drive the SDF. (b) Top, middle and bottom panes show
    the above experimental sequence carried out with a superposition of an
    \ground\ and a \metastable\ state, of the two \ground\ states, and of the two
    \metastable\ states respectively. Populations correspond to the
    two states highlighted to the right of each pane, which are the same states as
    in Figure \ref{fig_1} (d). Since the SDF detuning is $\omega_{\mathrm{SDF}}=5\kHz$,
    the atomic and motional states would be maximally entangled at $\tau_{\mathrm{SDF}}=100\us$.
    }\label{fig_2}
\end{figure}

To apply this gate scheme using $n$ qubits per ion, the $2^n$ atomic states that
encode them must experience the TBLS structure of Figure \ref{fig_1}(b).
For $n=2$, such states are readily found in ions with hyperfine structure. For
example, at sufficiently low quantization fields, the $\ket{F=\{1,2\}, m_F=0}$ states
in the \ground\ or \metastable\ levels display these TBLSs when the gate lasers
have the correct polarization, as shown in Figures \ref{fig_1}(d,e). Thus, control
of their polarization is the only hardware requirement
of the scheme, with quite generous margins for error (see Supplemental Material
\cite{supp}).

%

We experimentally demonstrate this scheme using two \Ba\ ions, which
store two qubits each using the atomic states above. The rightmost state
arrangement from Figure \ref{fig_1}(b) is used to optimize single-ion
operations \cite{vazquez-brennan_four_2026} (implemented with a global $1762\nm$ laser), so our scheme natively
implements a $ZZZZ$ gate. $Z{\id}Z{\id}$ and ${\id}Z{\id}Z$ gates can
be generated by rearranging the atomic states on the fly.
$ZZZ$ and the remaining $ZZ$ gates could also be implemented if individually
addressed single-ion operations were available, since these gates require the state
arrangements in each ion to be different.

As shown in Figure \ref{fig_1}(d), the SDFs that drive the gate are applied using two counter-propagating
$532\nm$ beams at $45^{\circ}$ and $-135^{\circ}$ to the quantization axis, whose intensity
at the ions is matched. Their polarizations are linear and parallel, and set to
null the differential TBLS on the \metastable\ states with the procedure described
in the Supplemental Material \cite{supp}. We check the polarization by driving SDFs on a
single ion. Before the SDF, a superposition of two polyqubit states is prepared,
which can only be undone if the SDF does not leave the atomic and motional states entangled
\cite{turchette_decoherence_2000}. As shown in Figure \ref{fig_2}, this is always
possible if two \ground\ or \metastable\ states are chosen, indicating that there
is no differential TBLS $\delta$, but not if the superposition is across the
two levels.

The beams also apply SBLSs between the \ground\ and \metastable\ levels that
induce large single-ion phases during the gate. We
mitigate their effect using standard techniques from monoqubits \cite{ballance_high-fidelity_2017}:
the SDF pulse is split into two halves, between which we
exchange the population of the \ground\ and \metastable\ levels (see End Matter).

\begin{figure}[t]
    \centering
    \includegraphics{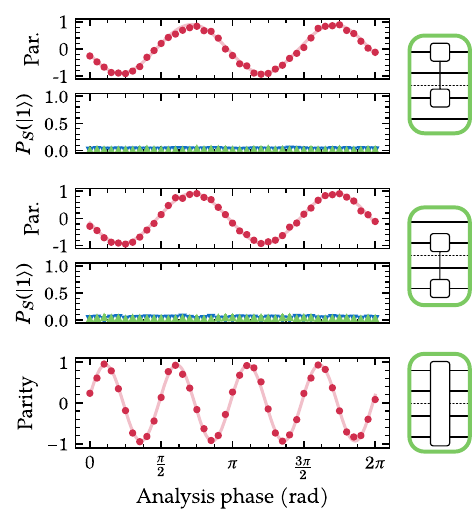}
    \caption[Figure 2]{Parity contrast measurements for GHZ states generated using
    $Z\id Z\id$ (top), $\id Z\id Z$ (middle), and $ZZZZ$ (bottom) gates, denoted
    by the circuit diagrams. Solid lines are sinusoidal fits, from which the contrast
    $C$ is extracted. For the two-qubit gates, the excited population of the spectator
    qubit in each ion is shown with blue and green chevrons below the contrast scans. Error bars
    are smaller than the markers.}\label{fig_3}
\end{figure}

The multi-qubit nature of the gates is then demonstrated by generating two- and
four-qubit Greenberger-Horne-Zeilinger (GHZ) states
$\ket{\psi_{\mathrm{GHZ}}}=\frac{1}{\sqrt{2}}(\ket{\mathbf{0}} + e^{i\phi}\ket{\mathbf{1}})$,
where $\ket{\mathbf{0}(\mathbf{1})}$ are the states in which all target
qubits are in $\ket{0(1)}$ and any spectators are in \ketz, and we allow for
some constant phase offset $\phi$. The GHZ fidelity is obtained from standard
population and parity contrast measurements \cite{monz_14-qubit_2011}, described
in the End Matter. All gates
display nearly identical fidelities of $\sim\!0.92$ irrespective of whether two or
four qubits are addressed. Furthermore, the spectator qubits are only weakly excited
when forming two-qubit GHZ states. Since they are in a superposition
during the gate, we conclude that their amplitudes and phases are unaffected by it.
Detailed values for the fidelity, parity contrast, and population measurements
are given in Table \ref{tab1:fidelities} of the End Matter.

We point out that, while these GHZ states involve different numbers of qubits, physically
they all are pairwise-entangled states of the form $\frac{1}{\sqrt{2}}\, (\ket{i\thincolon i}
+e^{i\phi}\ket{j\thincolon j})$. This apparent disparity arises because the
partition of the $16$-dimensional Hilbert space is different at the physical and
computational level \cite{zanardi_virtual_2001}.
The GHZ states generated by the $Z\id Z\id$, $\id Z\id Z$, and $ZZZZ$ gates have
$\ket{i}=\GroundFTwoZero$ and $\ket{j}=\MetaFOneZero,\ \MetaFTwoZero$,
and \GroundFOneZero\ respectively.

Analytical and numerical calculations of the GHZ infidelity due to various
sources are presented in the Supplemental Material \cite{supp} and summarized in Table
\ref{tab2:error_budget}. These predict that
most error sources affect two-ion polyqubit and equivalent monoqubit
gates almost identically. However, we find that the measured infidelity on polyqubit GHZ states is
considerably higher than on an equivalent monoqubit Bell pair, which is $1.0(7)\times10^{-3}$ \cite{leppard_quantum_nodate}
(using the $\GroundFTwoZero\leftrightarrow\MetaFTwoZero$ transition). 
The largest source of infidelity in the polyqubit experiment arises from stray single-ion phases
present after the SDF pulses. These were measured and partially
compensated for by modifying the phases of the $1762\nm$ pulses after the SDF,
although perfect compensation was not possible. We believe that these stray phases are not
fundamental to the gate. Instead, they may arise
from SBLSs that are not perfectly cancelled by the echo sequence and from
small frequency miscalibrations in the $1762\nm$ tones. The former can occur
because the SBLSs have components that commute with the echo sequence, and
because the beam intensities in the two SDF pulses do not match. The latter can
induce stray phases due to single-ion interference effects, which appear
because the $1762\nm$ transitions can drive population in a loop (see Supplemental
Material \cite{supp}). Nonetheless,
the measured GHZ infidelity ($\sim\!9\times10^{-2}$) is still larger than the sum
of the predicted errors ($6.025\times10^{-2}$),
which may be due to currently unknown sources of error. Technical sources of infidelity
such as these stray phases must be mitigated to determine whether this is the case.

\begin{table}
    \centering
    \begin{tblr}{l c c}
        \toprule 
        \textbf{Error source} & \SetCell[c=2]{c} \textbf{GHZ infidelity} ($\times10^{-3}$) & \\
        \midrule
        Motional dephasing & ~~~~~~~ $2.5$ & \SetCell[r=6]{l}
            $\left. \begin{array}{l}\\ \\ \\ \\ \\ \\ \\ \\ \end{array} \right\}12.5$\\ 
        Motional heating & ~~~~~~~ $<0.01$ &\\
        Coupling to spectator mode & ~~~~~~~ $8.0$ &\\ 
        Oscillating single-beam LS & ~~~~~~~ $< 0.01$ &\\ 
        Scattering & ~~~~~~~ $0.04$ &\\ 
        Laser intensity noise & ~~~~~~~ $2.0$ &\\ 
        \hline[dashed]
        Polarization & ~~~~~~~ $< 0.01$ &\\ 
        Magnetic field noise & ~~~~~~~ $0.52$ &\\ 
        Stray single-ion phase shifts & ~~~~~~~ $42.2$ &\\
        Single-ion operations & ~~~~~~~ $5.0$ &\\
        \midrule
        \textbf{Total} & ~~~~~~~ $60.25$ &\\
        \bottomrule 
    \end{tblr}
    \caption[Predicted errors]{Simulated sources of error for the circuit that
    generates four-qubit GHZ state (without the analysis pulses). The first five
    sources of error (above the dashed line) also affect monoqubit
    two-ion gates on the magnetically insensitive
    $\GroundFTwoZero\leftrightarrow\MetaFTwoZero$ transition: the predicted ($1.25\times10^{-2}$)
    and measured ($1.0(7)\times10^{-2}$) errors agree well.}
    \label{tab2:error_budget}
\end{table}

%
%
We have proposed a scheme to natively implement two-qubit
gates between ions that store polyqubits. These gates, alongside previously demonstrated
single-ion gates \cite{bian_architecture_2026,cao_emulating_2024,shi_efficient_2026},
form a universal gate set that is assumed by most common compilers
\cite{javadi-abhari_quantum_2024}. This allows standard qubit algorithms to
be executed on multi-level architectures, thereby simultaneously harnessing the advantages of
qubits and multi-level systems. Our synthesis of a four-qubit GHZ state with a
single LS operation exemplifies the achievable reductions in gate count: an equivalent
monoqubit circuit would require $3$ two-qubit LS or MS operations \cite{cruz_efficient_2019}.

Having demonstrated two-qubit gates, future work could focus on the implementation
and application of more exotic multi-qubit gates. Native two-ion MS, LS,
and Cirac-Zoller \cite{cirac_quantum_1995} operations
apply different (multi-qubit) gates in polyqubits, though they are all
equivalent in monoqubits. An apparatus that can exploit all these
gate mechanisms could directly implement a large set of multi-qubit gates, resulting
in more efficient decompositions of various gates and shallower circuits than is
possible with monoqubit processors.


\begin{acknowledgments}
    The authors gratefully acknowledge Dr. Raghavendra Srinivas's contribution in
    proofreading early versions of the text. This work was supported by a UKRI FL
    Fellowship (MR/S03238X/1), the U.K. Hub for Quantum Computing via Integrated
    and Interconnected Implementations (EP/Z53318X/1) and the U.S. Army Research
    Office (W911NF-20-1-0038). S.M.D. acknowledges funding from the Jowett
    scholarship from Balliol College, Oxford.
\end{acknowledgments}

A.V.B. conceived the experiments, led them with assistance from S.M.D., J.D.L.
and W.R.C., and analyzed the data with assistance from S.M.D. and D.P.N.;
A.V.B., J.D.L., S.M.D. and W.R.C. updated and maintained the apparatus with
assistance from D.P.N.; A.V.B. wrote the manuscript with input from S.M.D.
and W.R.C.; C.J.B. supervised the work and secured funding.


%

\clearpage
\onecolumngrid

\begin{center}
    {\large\bfseries End Matter\par}
\end{center}

\vspace{0.5cm}

\twocolumngrid
\appendix%
\section{Methods}\label{appsec:circuits}

\subsubsection{Single-ion gates}

\begin{figure}[t]
    \centering
    \includegraphics{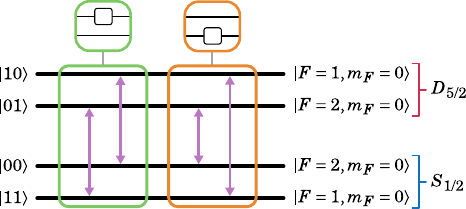}
    \caption[Figure 4]{The four $1762\nm$ transitions that can be driven (pink arrows)
    between the four polyqubit states. The atomic state that stores each computational
    state is shown on the right. Applying the same operation on the correct
    pair of transitions implements single-qubit gates optimally.}\label{fig_4}
\end{figure}

Figure \ref{fig_4} shows the set of transitions between the polyqubit states that can
be driven with the $1762\nm$ laser to implement single-ion single- and two-qubit gates.
These are implemented in parallel on the two
ions, since the laser is global. Single-qubit gates use two
pulses that apply the gate unitary on the transitions in which only the target qubit
changes state. The laser frequency is set with an electro-optic modulator (EOM) to
span the large splitting between the two \ground\ hyperfine levels ($8.03\GHz$).
Transitions from either level are driven with the $+1$ or $-1$ modulation sidebands,
with the carrier frequency set so that only one sideband is resonant at a time
\cite{vazquez-brennan_four_2026}.

As discussed in the main text, $ZZ$ gates can be synthesized from $ZZZZ$ ones by
rearranging the states before and after the gate. Computationally, this is equivalent
to surrounding the $ZZZZ$ gate with intra-ion \CNot\ gates as per the circuit identities in
Figure \ref{fig_6}. These gates
require a single pulse on the transition connecting the states in which the control qubit is in
\keto.

\subsubsection{State-Dependent Forces}

The mode excited during the SDF is a radial rocking mode at $1.51\MHz$, with a
negligible heating rate and a coherence time of $78(6)\ms$ and $1.9(1)\ms$
measured with and without a motional spin-echo respectively. Due to the trap geometry,
the mode direction is angled at $45^\circ$ to the $532\nm$ beams.

The echo sequence that cancels the SBLSs from the gate beams described in the main
text is equivalent to an $R_x(\pi)$ gate on one qubit (chosen to be the one with
the fastest Rabi frequencies). The phase of the second SDF pulse was not altered,
so the motional loops must be closed in each pulse. Since a detuning
$\omega_{\mathrm{SDF}}=12.5\kHz$ was used, the duration of each SDF pulse was $\tau=80\us$.
The desired geometric phase was applied by modifying the laser power.

\subsubsection{State Preparation and Measurement}

A $\pi$-polarized $493\nm$ laser resonant with the $\ground\leftrightarrow\Ponehalf$
dipole transition, and a $650\nm$ that repumps population from the \Dthreehalf\
level (not shown in Figure \ref{fig_1}) are used for state preparation and measurement
(SPAM) operations. EOMs are used in each beam path to simultaneously
target many hyperfine transitions \cite{sotirova_trapped_nodate}.

For state-preparation, we only turn on the $493\nm$ sidebands that drive transitions
to the \Pthreehalf\ $F=2$ sublevel. This optically pumps population into the
\GroundFTwoZero\ state because of the $\Delta F=0$, $\Delta m_F\neq0$ dipole
selection rule \cite{sotirova_high-fidelity_2024}.

\begin{figure*}
    \centering
    \includegraphics{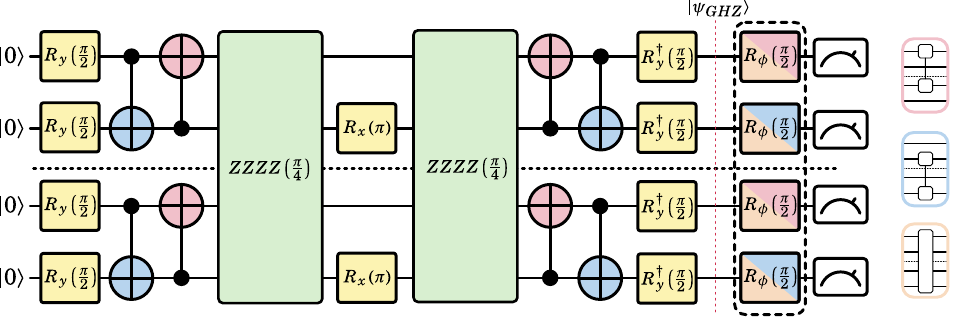}
    \caption[Figure 5]{Circuit used for the generation and analysis of two- and 
    four-qubit GHZ states. Gates surrounded by a dashed box are only used for
    contrast measurements, while the other gates are used to generate the states
    at the point marked with a dashed red line.
    The yellow $R_x(\pi)$, $R_y(\frac{\pi}{2})$ and $R_y^\dag(\frac{\pi}{2})$ single-qubit and the
    two-ion $ZZZZ(\frac{\pi}{4})$ gates are always used, while the color of the
    other gates indicates whether they are used in the $ZZ$ (red
    and blue) or the $ZZZZ$ gate circuits (orange). Note that some gates are used
    in more than one circuit.}\label{fig_5}
\end{figure*}

Reading out the polyqubit is done with the same procedure as for qudits \cite{low_practical_2020,low_control_2025}.
First, the $\ket{11}$ state is shelved to the \metastable\ level with a $1762\nm$
pulse, leaving only the $\ket{00}$ in the \ground\ level. The ion fluorescence
is then observed while all $493\nm$ and $650\nm$ tones are on, signalling that
the $\ket{00}$ state is measured if the fluorescence is high (a bright outcome), or projecting onto
the \metastable\ level states if it is low (a dark outcome). This procedure is repeated with another
polyqubit state in the \ground\ level, until all states but one have been checked.
The measurement outcome is either the first state to fluorescence, or the
unchecked state if no fluorescence is observed. The probability of measuring the
leftmost qubit in \ketz\ is $p^{(l)}_{\ketz}=p_{\ket{00}} + p_{\ket{01}}$, where
$p_{\ket{q_1q_0}}$ is the probability of measuring state $\ket{q_1q_0}$ (and analogously
for the rightmost qubit).

We additionally generalize the heralded SPAM protocol from \cite{sotirova_high-fidelity_2024}
to multi-level systems that heralds shots in which leakage errors occur, allowing them
to be discarded (via post-selection) and thus eliminating their effect. This only
requires observing fluorescence three additional times. To check
for errors in state-preparation, the $\ket{00}$ state is shelved to the \metastable\
level after optical pumping and fluorescence is observed. If no errors occurred,
this should be dark, in which case the population is projected to the \metastable\
level state. The population is returned to the \ground\ level before continuing
the experiment. Any leakages to the \ground\ level during state preparation or
during the experimental sequence are heralded directly before the
measurement operation, by observing fluorescence with all states shelved to the
\metastable\ level. If no leakages occurred, this should be dark. We then perform a regular
measurement operation, after which fluorescence is observed once more. An error
has occurred if this and all fluorescence observations in the measurement yield dark.

\section{Gate Circuits}

\begin{figure}[t]
    \centering
    \includegraphics{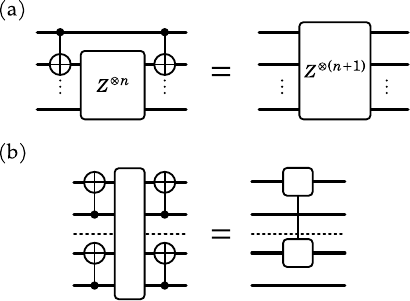}
    \caption[Figure 6]{(a) Circuit identity that converts a $Z^{\otimes n}$
    gate to a $Z^{\otimes (n+1)}$ one. An analogous circuit can be used to
    convert it to a $Z^{\otimes (n-1)}$ gate, since a \CNot\ gate is its own
    inverse. (b) Applying the identity in (a) to generate a $Z\id Z\id$ gate
    from a $ZZZZ$ gate using only single-ion \CNot\ gates.}\label{fig_6}
\end{figure}

\begin{table}
    \centering
    \begin{tblr}{c | c c c c }
        \toprule 
        \textbf{Gate} & \textbf{Fidelity} & $C$ & $P$ & $P_{S}$\\
        \midrule
        $Z{\id}Z{\id}$ & 0.912(7) & 0.90(1) & 0.928(9) & 0.018(5)\\
        ${\id}Z{\id}Z$ & 0.919(6) & 0.923(8) & 0.915(10) & 0.050(8)\\
        $ZZZZ$ & 0.918(7) & 0.933(8) & 0.90(1) & -- \\
        \bottomrule
    \end{tblr}
    \caption[GHZ Fidelities]{State fidelity, parity contrast $C$, and population
    measurement $P$ for two- and four-qubit GHZ states. The excited spectator
    population during the population measurement ($P_{S}$) is also
    given for the two-qubit GHZ states.}
    \label{tab1:fidelities}
\end{table}

The circuits used to prepare and evaluate the fidelity of the two- and four-qubit
GHZ states are shown in Figure \ref{fig_5}. First, the ion motion is cooled to the
ground state with Doppler, electromagnetically-induced transparency \cite{huang_electromagnetically_2024}
and resolved sideband cooling. The $\ket{00}$ state is then prepared, after which
all qubits are placed in an even superposition. We now apply the two-loop SDF,
surrounded by any necessary single-ion \CNot\ gates to rearrange the computational
states. A final set of $R_y(-\pi/2)$ gates prepares
a GHZ state of the target qubits, with any idle qubits remaining in \ketz.
The phase of the $1762\nm$ pulses that implement the \CNot\ and $R_y(-\pi/2)$
gates after the SDF is manually set to account for the uncompensated phases discussed
in the main text (see Supplemental Material \cite{supp}). To measure the GHZ population
$P=p_{\ket{\mathbf{0}}} + p_{\ket{\mathbf{1}}}$, where $p_{\ket{\mathbf{0}(\mathbf{1})}}$
is the probability of finding the polyqubits in state $\ket{\mathbf{0}(\mathbf{1})}$
as defined in the main text, the GHZ state is immediately read out after its preparation.
The parity contrast $C$ is found by applying $R_{\phi}(\pi/2)=e^{-i\pi \hat{\sigma}_\phi/4}$
gates only on the qubits in the GHZ state. The parity $p_{e} - p_{o}$, where $p_{e(o)}$ is the probability of
measuring the target qubits in a state with an even (odd) number of qubits in \ketz,
displays oscillations in the phase $\phi$ with periodicity $2\pi/N$. Their
amplitude is the parity contrast $C$.

The measured fidelity, parity contrast, population and spectator population
for all four gates is shown in Table \ref{tab1:fidelities}.

\clearpage
\SMcitationlinks

\title{Supplemental Material for Native two-qubit gates between ions hosting multiple qubits}
\maketitle%
\onecolumngrid%
\renewcommand{\thefigure}{S\arabic{figure}}%
\setcounter{figure}{0}%
\section{I. Derivation of LS gate with arbitrary beam geometry}

Here, we derive the action of an LS gate on a multi-level system. This is a simple
extension of the analysis on monoqubits, which can be found throughout the literature
\cite{leibfried_experimental_2003,ballance_high-fidelity_2017,schafer_fast_2020,sawyer_wavelength-insensitive_2021}.
An alternative derivation can be found in Reference \cite{kamenskikh_analysis_2026}. 

We begin by writing the Hamiltonian on both ions as a sum of the Hamiltonian on
each ion:
\begin{equation}\label{eq3:simple_two_ion_H}
    H_T(t) = H_2(t) \otimes \id + \id \otimes H_1(t).
\end{equation}
Each single-ion Hamiltonian off-resonantly couples the atomic states
$\ket{\nu}$ used for computation to a set of excited states $\ket{\epsilon}$ via
two lasers, the ``red'' and ``blue'' lasers, which are very far detuned from any allowed atomic transition. Their
relative detuning is $\omega^{(b)} - \omega^{(r)}=\omega_\delta$, which we assume to be close
to the frequency of one of the motional modes, but far away from any transition.
Furthermore, all $\ket{\nu}\leftrightarrow\ket{\epsilon}$ are assumed to be dipole transitions.
Then, in the interaction picture with respect to the atomic energies, each
single-ion Hamiltonian is given by
\begin{equation}
    H_j = -\frac{\hbar}{2}\sum_{i,\nu,\epsilon}\tilde{\Omega}_{\nu\epsilon,j}^{(i)}
    e^{-i\left( \delta_{\nu\epsilon}^{(i)} t - \mathbf{k}^{(i)}\cdot\mathbf{r}_j - \phi^{(i)}_j \right)}
    \ketbra{\epsilon}{\nu} + h.c.
\end{equation}
Here, $\tilde{\Omega}_{\nu\epsilon,j}^{(i)}$ is the Rabi frequency for the
$\ket{\nu}\leftrightarrow\ket{\epsilon}$ transition due to the $i\mth$ beam ($i\in\{r,b\}$)
in the $j\mth$ ion (we use tildes to differentiate from the SDF Rabi frequency later);
$\delta^{(i)}_{\nu\epsilon} = \omega^{(i)} - \omega_{\nu\epsilon}$ is the detuning
of the $i\mth$ beam from the $\ket{\nu}\leftrightarrow\ket{\epsilon}$ transition; $\mathbf{k}^{(i)}$ is the wavevector of the
$i\mth$ beam; $\mathbf{r}_j$ is the position operator of the $j\mth$ ion;
and $\phi^{(i)}_j$ is the initial phase of the $i\mth$ beam at the position of the $j\mth$
ion.

We can now take the James-Jerke approximation \cite{james_effective_2007}. This yields
diagonal terms due to TBLSs and terms proportional to $\ketbra{\nu}{\nu'}$
that would drive Raman transitions. Since we are assuming that $\omega_\delta$ is
far away from any transition frequency, we neglect the latter. The light shift terms
include single-beam TBLSs that are nulled with the echo scheme used in the circuit
of Figure \begin{NoHyper}\ref{fig_5}\end{NoHyper} in the main text and will thus be ignored.
The relevant terms that generate the SDF are
\begin{align}\label{eq3:JJ_ham_with_phases}
        H_j &= \frac{\hbar}{4 \delta_l} \sum_\nu \sum_\epsilon 2 \mathrm{Re}\left\{
            \left(\tilde{\Omega}^{(b)}_{\nu\epsilon,j}\right)^* \tilde{\Omega}^{(r)}_{\nu\epsilon,j}
            e^{i\left( \omega_\delta t - \boldsymbol{\delta} \mathbf{k}\cdot \mathbf{r}_j - \delta\phi_j \right)}
            \right\}
            \ketbrasing{\nu} \\
        &= \frac{\hbar}{2 \delta_l} \sum_\nu \sum_\epsilon \left| 
            \left(\tilde{\Omega}^{(b)}_{\nu\epsilon,j}\right)^* \tilde{\Omega}^{(r)}_{\nu\epsilon,j}
            \right|
            \cos\left( \omega_\delta t - \boldsymbol{\delta} \mathbf{k}\cdot \mathbf{r}_j - \delta\phi_j - \tilde{\phi}_{\nu\epsilon,j}\right)
            \ketbrasing{\nu}
\end{align}
with $\boldsymbol{\delta} \mathbf{k} \triangleq \mathbf{k}^{(b)} - \mathbf{k}^{(r)}$,
$\delta\phi_j \triangleq \phi^{(b)}_j - \phi^{(r)}_j$ and approximating
$\delta^{(i)}_{\nu\epsilon}\approx\delta_l$ in the denominator, since both
lasers are approximately equally detuned from all transitions. The phases
$\tilde{\phi}_{\nu\epsilon,j}$ appear because the Rabi frequencies are generally complex
so, for arbitrary beam polarizations,
$\left(\tilde{\Omega}^{(b)}_{\nu\epsilon,j}\right)^* \tilde{\Omega}^{(r)}_{\nu\epsilon,j}
= \left| \left(\tilde{\Omega}^{(b)}_{\nu\epsilon,j}\right)^* \tilde{\Omega}^{(r)}_{\nu\epsilon,j} \right|e^{-i\tilde{\phi}_{\nu\epsilon,j}}$.
These phases generally depend on the change in $m_F$ in the $\ket{\nu}\leftrightarrow\ket{\epsilon}$
transition and the polarization of the $j\mth$ beam, so the inner sum in \eqref{eq3:JJ_ham_with_phases} contains interfering
terms that affect the amplitude and phase of each SDF. The
state-dependent phase shift also can affect the force's amplitude via the
coupling strength to the motional mode (see Equation \eqref{eq3:two_ion_SDF} later).

The inner sum of sinusoids in \eqref{eq3:JJ_ham_with_phases} is equal to a single sinusoid,
whose amplitude is the TBLS $\Delta\omega_\nu^{(j)}$. Using this
and the fact that the extent of the motional wavefunction is small over a wavelength,
we can write
\begin{align}\label{eq3:JJ_ham_without_phases}
    H_j &= \hbar \sum_\nu \Delta\omega_\nu^{(j)} \cos\left( \omega_\delta t - \boldsymbol{\delta} \mathbf{k}\cdot \mathbf{r}_j - \delta\phi_j - \phi_{\nu,j}\right)
            \ketbrasing{\nu} \\
        &\approx \hbar \sum_\nu \Delta\omega_\nu^{(j)} \left[
            \cos\left( \omega_\delta t - \delta\phi_j - \phi_{\nu,j}\right)
            + \boldsymbol{\delta} \mathbf{k}\cdot \mathbf{r}_j \sin\left( \omega_\delta t - \delta\phi_j - \phi_{\nu,j}\right)
            \right] \ketbrasing{\nu}.
\end{align}
Both the TBLSs $\Delta\omega_\nu^{(j)}$ and the phases $\phi_{\nu,j}$ are functions
of $\tilde{\Omega}_{\nu\epsilon,j}^{(b,r)}$ and $\tilde{\phi}_{\nu\epsilon,j}$,
found by evaluating the inner sum in \eqref{eq3:JJ_ham_with_phases}. However, for specific beam geometries,
$\left(\tilde{\Omega}^{(b)}_{\nu\epsilon,j}\right)^* \tilde{\Omega}^{(r)}_{\nu\epsilon,j}\in\mathbb{R}$
for any $\ket{\nu}$ or $\ket{\epsilon}$, which makes $\tilde{\phi}_{\nu\epsilon}=0$
and thus $\phi_\nu=0$ and
$\Delta\omega_\nu^{(j)}=\sum_\epsilon \left(\tilde{\Omega}^{(b)}_{\nu\epsilon,j}\right)^* \tilde{\Omega}^{(r)}_{\nu\epsilon,j}/ 2\delta_l$. In particular,
This occurs for counter-propagating beams whose polarization vectors are the same,
as is the case in the experiments. Furthermore, the Rabi frequencies due to each
beam are the same if their intensity at the ions
is matched, in which case we can drop the dependence on $j$ from the TBLS. This
is the case in the experiment, but it is kept here for generality.

The term proportional to the cosine in \eqref{eq3:JJ_ham_without_phases} leads to a time-varying
shift in the energy of the atomic states due to the beating intensity of the beams.
This term depends on the initial phase of
the two-beam beat note, which is difficult to control.
It is usually dealt with by ramping the beam intensity at the beginning and end of each
pulse, which effectively nulls its effect by averaging over this initial
phase \cite{ballance_high-fidelity_2017}. We thus neglect it here and analyze its contribution in Section IV.

The second term includes the dependence on the ion's position through
$\boldsymbol{\delta} \mathbf{k}\cdot \mathbf{r}_j = \sum_{n} \eta_{n} \cos \gamma_{n}^{(j)}\, \xi^{(n)}_j (a_{n} + a_{n}^\dag)$
where $\xi^{(n)}_j$ is the participation of the $j\mth$ ion in the $n\mth$ mode;
$\eta_{n}$ is the mode's Lamb-Dicke parameter; $a^\dag_{n},\ a_{n}$ are the
creation and annihilation operators for each mode; and $\gamma_{n}^{(j)}$ is the
angle between the $j\mth$ beam and the $n\mth$ mode's projection vector. Next, we transform to the
interaction picture with respect to the ion's motion and invoke the rotating
wave approximation. We additionally assume that the beam detuning is
close to the oscillation frequency of just the $m\mth$ mode, so that
$\omega_\delta = \omega_m + \omega_{\mathrm{SDF}}$, and all other modes are multiplied by
fast-rotating terms and thus negligible. The effect of off-resonant coupling to
these modes is considered in Section IV. Thus, the single-ion Hamiltonians are
reduced to
\begin{equation}
    H_j = - \frac{i\hbar}{2}\sum_\nu \Delta\omega_\nu^{(j)}\xi_j
        \left( a^\dag e^{i(\omega_{\mathrm{SDF}} t - \delta\phi_j - \phi_{\nu,j})} - a e^{-i(\omega_{\mathrm{SDF}} t - \delta\phi_j - \phi_{\nu,j})} \right) 
        \ketbrasing{\nu}
\end{equation}
where we have dropped the label of the motional mode for brevity. Then, we can write the
full two-ion Hamiltonian \eqref{eq3:simple_two_ion_H} as
\begin{equation}\label{eq3:full_two_gate_ham}
    H = -\frac{i\hbar}{2} \sum_{\nu,\mu} \left(
        \OmegaNM e^{i\omega_{\mathrm{SDF}} t} a^\dag - \OmegaNM^*e^{-i\omega_{\mathrm{SDF}} t} a 
        \right)
        \ketbrasing{\nu:\mu}
\end{equation}
with the SDF Rabi frequencies
\begin{equation}\label{eq3:two_ion_SDF}
    \OmegaNM  \triangleq \eta 
        \left(\Delta\omega_{\nu}^{(2)}\xi_2 \cos \gamma^{(2)} e^{-i(\delta\phi_2 + \phi_{\nu,2})}
        + \Delta\omega_{\mu}^{(1)}\xi_1 \cos \gamma^{(1)} e^{-i(\delta\phi_1 + \phi_{\mu,1})}\right).
\end{equation}
The unitary generated by \eqref{eq3:full_two_gate_ham} can be calculated using the
Magnus expansion \cite{blanes_magnus_2009} which terminates at second order,
yielding
\begin{equation}\label{eq3:gate_unitary}
    U_{LS}(t) = \sum_{\nu,\mu}D\left( \alpha_{\nu,\mu}(t) \right) e^{i\Phi_{\nu,\mu}(t)}
        \ketbrasing{\nu:\mu}
\end{equation}
and
\begin{gather}
    \alpha_{\nu,\mu}(t) = -\frac{\OmegaNM }{\omega_{\mathrm{SDF}}}e^{i\omega_{\mathrm{SDF}} t / 2}
    \sin\left(\frac{\delta t}{2}\right)\label{eq3:alpha_nu_mu} \\
    \Phi_{\nu,\mu}(t) = \frac{|\OmegaNM |^2}{4\omega_{\mathrm{SDF}}^2}\left(\omega_{\mathrm{SDF}} t - \sin(\omega_{\mathrm{SDF}} t)\right).
    \label{eq3:phi_nu_mu}
\end{gather}
The displacement operators $D(\alpha)$ excite the motional state and cause it to
traverse circular trajectories, or ``loops'', in phase space. Since this excitation depends on the
atomic state of the ions, these are generally entangled with the motion. However,
at times $\tau_g=2K\pi/\omega_{\mathrm{SDF}}$, the motional trajectories return
to the origin for all states: at these times, the atomic and motional states
disentangle. Then, the gate operator reduces to
$U_{LS}(\tau_g) = \sum_{\nu,\mu}e^{i\Phi_{\nu,\mu}(\tau_g)}\ketbrasing{\nu:\mu}$.

We now assume that the states exhibit the desired TBLS structure, a radial rocking mode is used
to mediate the gate, and the beam geometry from the main text is used, as per the
main text. In this case, the SDF Rabi frequencies can only take certain values:
if the TBLS on $\ket{\nu}$ and $\ket{\mu}$ is the same, $\Omega\subNM=0$, while
otherwise $\Omega\subNM=\pm\Omega$ with
\begin{equation}\label{eq:omega_sleepy_gates}
    \Omega=\frac{\eta\Delta}{2},
\end{equation}
where $\Delta$ is the center-of-mass TBLS and the sign depends on whether the state that
shifts up is in the first or second ion. To generate a GHZ state,
the two-ion states with non-zero SDF Rabi frequencies must acquire a phase $\Phi\subNM=\pi/4$.
This implies that, for a $K$-loop gate of duration $\tau_g$,
$\Delta = \frac{2\sqrt{2K}\pi}{\eta \tau_g}=\frac{\sqrt{2}\omega_{\mathrm{SDF}}}{\eta\sqrt{K}}$.

\section{II. Setting the beam polarization}\label{supp:beam_polarisations}

\begin{figure*}
    \centering
    \includegraphics{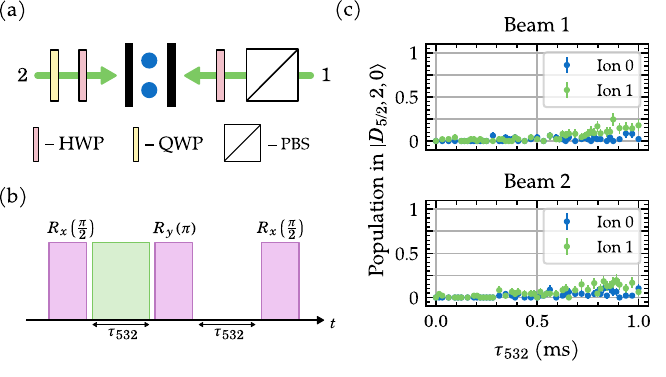}
    \caption[Supplemental Material: Setting Polarization]{(a) Optics to set the
    polarization of the two $532\nm$ beams. We set the polarization of beam
    $1$ and then beam $2$ using the procedure in the text. (b) Experimental
    sequence to measure the differential SBLS on the \MetaFTwoZero\ and \MetaFOneZero\ states,
    which are considered as a single qubit. The experiments start in \MetaFTwoZero.
    Each thin pink box denotes a sequence of
    $1762\nm$ pulses that implement the corresponding target gate (via the \ground\ states). The
    wide green box indicates when one of the $532\nm$ beams is on. This implements
    a spin-echo sequence that ensures phase is only accumulated due to the $532\nm$ pulse;
    if no phase is accumulated, the state is flipped. (c) The population in the
    \MetaFTwoZero\ state of each ion as the duration of the $532\nm$ pulse is scanned, for
    each beam as labelled in (a). The increase in population at long durations
    is consistent with a spin-echo coherence time of $\sim10\ms$ limited by
    magnetic field noise.}\label{fig:setting_polarisation}
\end{figure*}

As per Figure \begin{NoHyper}\ref{fig_1}\end{NoHyper}(e) of the main text, the
differential TBLS on the polyqubit states in the \metastable\ level is nulled
when the polarization of both $532\nm$ lasers is linear and they are at an
angle $\theta\approx\pm35.2^\circ$ to the $x-z$ plane.
At this polarization, the SBLS between the two states due to each beam is also nulled, which can
be used as a signal to set the polarization using the circuit of Figure \ref{fig:setting_polarisation}(b).

However, if each beam is set
independently, their polarization angles could have different signs. To avoid this,
the polarization of one beam is set, and that of the other is matched using the
optics shown in Figure \ref{fig:setting_polarisation}(a). The first
polarization is set by using a single half-wave plate (HWP) downstream from the
transmission of a polarizing beamsplitter (PBS), which makes the polarization linear.
Then, the polarization of the second beam is set using an HWP and quarter-wave
plate (QWP) on the other side of the trap, adjusted until the transmission
through the PBS is maximized. The polarization optics are placed as close to the
trap as possible, to avoid any birefringence in other optics making the polarization
elliptical. Once this is done, the SBLS due to each beam is negligible, as shown
in Figure \ref{fig:setting_polarisation}(c).



\section{III. Single-ion phases}

\begin{figure}
    \centering
    \includegraphics{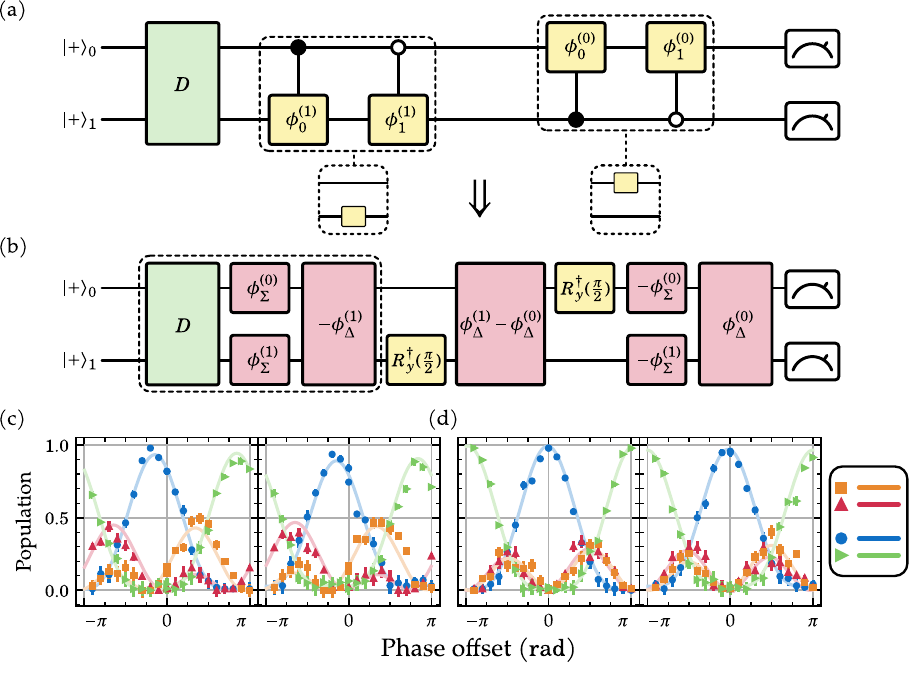}
    \caption[Calibration of the closing phases]{(a) Detail of the $1762\nm$ pulses that
    implement the closing $R_y^\dag\left(\frac{\pi}{2}\right)^{\otimes2}$
    gates on a single ion. Each pulse applies a controlled rotation (yellow) conditioned
    on different values of the control qubit, all of which ideally should be a
    controlled $R_y^\dag\left(\frac{\pi}{2}\right)$. The desired $R_y^\dag\left(\frac{\pi}{2}\right)$ gate applied by
    each pair is shown below the circuit diagram. Frequency miscalibrations
    rotate the phase of the controlled gate by the angle $\phi_{0/1}^{(0/1)}$, where
    the subscript indicates whether the gate is controlled on \ketz\ or \keto\
    and the subscript denotes the gate's target qubit within the ion.
    A diagonal unitary $D$ (green) may also be acquired over the SDF pulse. Both
    effects lead to stray phases. (b)
    The imperfect controlled rotations can be rewritten as perfect ones (which
    thus reduce to pure $R_y^\dag\left(\frac{\pi}{2}\right)$ gates in yellow) and $Z$ and
    $ZZ$ gates (red), whose rotation angles are given by
    $\phi^{(i)}_{\Sigma,\Delta}=\left(\phi^{(i)}_0\pm\phi^{(i)}_1\right)/2$.
    The set of gates before the first $R_y^\dag\left(\frac{\pi}{2}\right)$ gate
    can be corrected together. The last three diagonal gates have no impact on the measurement. 
    (c) To measure the stray phases, we add an offset to the axis angle of each
    control gate in (a) and scan it. The populations of
    the four polyqubit states are shown for each ion in the two panes. These are
    shifted off-center primarily due to a $Z$ rotation on the $0\mth$ qubit, which
    is the one that is not echoed by the gate circuit. (d) The stray phases are
    corrected using virtual rotations, though the correction
    is not perfect. In (c,d), the population in the different states is denoted by the
    diagram to the right of (d).}\label{fig:closing_phases}
\end{figure}

There exist various mechanisms that can lead to unwanted single-ion diagonal gates
directly before the set of closing $R_y^{\dag}\left(\pi/2\right)$ rotations in
the gate circuits of Figure \begin{NoHyper}\ref{fig_5}\end{NoHyper} in the main text.
Two such mechanisms are shown in Figure \ref{fig:closing_phases}(a):
SBLSs induced by the $532\nm$ lasers that are not perfectly cancelled by the echo,
and miscalibrations in the $1762\nm$ transition frequencies. As discussed in Section
IV and \cite{vazquez-brennan_four_2026}, even small frequency miscalibrations may
lead to large errors in our system, which can be corrected by compensating the
unwanted phases they induce.

To measure these phases, we apply the circuit of Figure \begin{NoHyper}\ref{fig_5}\end{NoHyper}
in the main text without the analysis
pulses, but detuning the beatnote frequency of the $532\nm$ beams far from any
motional mode. This ensures that no motional excitation occurs, so the only
interactions are single-ion. We then jointly scan the phase of the four pulses that
implement the $R_y^\dag(\pi/2)$ pulses, each of which implements a controlled
gate as shown in Figure \ref{fig:closing_phases}(a) -- this is equivalent to scanning
the axis angle of the $R_y^\dag(\pi/2)$ gates in Figure \ref{fig:closing_phases}(b). The
resulting traces are fitted to a simulation of the circuit in Figure \ref{fig:closing_phases}(b) to
extract the phases of the stray diagonal gates. We find that the majority
of the stray phase results in a single-qubit $Z$ rotation by $2\pi\times0.13\rad$
on the qubit that is not echoed in the gate circuit of Figure \begin{NoHyper}\ref{fig_5}\end{NoHyper}
in the main text.

These are corrected by modifying the phases of the $1762\nm$ pulses to implement
virtual rotations \cite{vazquez-brennan_four_2026}.
It was not possible to completely cancel the phases on both ions simultaneously,
as shown in Figure \ref{fig:closing_phases}(d). This may be due to an imbalance
in $532\nm$ power in the two ions or magnetic field inhomogeneity leading to a
difference in the frequency of the quadrupole transitions. After measuring the
remaining phase shifts once the partial correction is applied, we simulate the circuit of Figure
\ref{fig:closing_phases}(b) to calculate the infidelity on a GHZ state. We find
this to be $\sim42\times10^{-3}$.



\section{IV. Sources of errors}\label{sup_sec:errors}

\subsection{Control errors}

We consider errors due to the motional loops not closing due to imperfectly set
control parameters (gate detuning and duration, and laser power). While the experimental
miscalibration in these parameters is difficult to estimate, and thus errors due
to them are not considered, the resulting expressions are useful for finding the
error due to other sources.

We first consider the effect of an arbitrary LS gate on two
ions containing $d$ states each. We will find the fidelity to the atomic state at
the nearest loop closure point, which we write as
\begin{equation}\label{eq5:arb_targ_state}
    \rho_{Id} = \frac{1}{d^2}\sumNMXC e^{i\left(\Phi\subNM - \Phi\subXC\right)}\ketbraNMXC
\end{equation}
for some target geometric phases $\Phi\subNM$ acquired on state $\ket{\nu\thincolon\mu}$.
The errors with the TBLS structure of Figure \begin{NoHyper}\ref{fig_1}\end{NoHyper}
in the main text are then obtained as a special case.

\subsubsection{Errors on arbitrary LS gates}

The ions are initialized to the state $\rho(0)=\rho_A\otimes\rho_T$, with
$\rho_A=\frac{1}{d^2}\sumNMXC\ketbraNMXC$ an even superposition of atomic
states and $\rho_{T}=\sum_n \frac{\bar{n}^n}{(1+\bar{n})^{n+1}}\ketbrasing{n}$
a thermal motional state with mean occupation $\bar{n}$.
This is then evolved by the gate unitary $U(t)$ from \eqref{eq3:gate_unitary}, yielding the
state
\begin{equation}\label{eq5:two_ion_state_arb_t}
    U(t)\rho(0) U^\dag(t) = \frac{1}{d^2}\sumNMXC
        e^{i\left( \tilde{\Phi}\subNM - \tilde{\Phi}\subXC \right)} \ketbraNMXC \otimes
        D\left(\alpha\subNM(t)\right) \rho_T D\left( - \alpha\subXC(t) \right)
\end{equation}
where the $\tilde{\Phi}\subNM$ are the actual geometric phases imparted in the
erroneous operation. The reduced atomic state is obtained by taking the partial trace with respect
to the motion:
\begin{equation}\label{eq5:two_ion_at_state}
    \rho_A(t) = \frac{1}{d^2}\sumNMXC
        e^{i\left( \tilde{\Phi}\subNM - \tilde{\Phi}\subXC - \mathrm{Im}(\alpha\subXC\alpha\subNM^*) \right)}
        e^{-\left(\bar{n} + 1/2\right)\left|\alpha\subNM - \alpha\subXC\right|^2}
        \ketbraNMXC.
\end{equation}
The fidelity with respect to the target state \eqref{eq5:arb_targ_state} is then
\begin{equation}\label{eq5:loop_closure_fid}
    \mathcal{F} = \mathrm{Tr}\left( \rho_A(t) \rho_{Id} \right)
        = \frac{1}{d^4} \sumNMXC
        \cos\left(\Delta\tilde{\Phi}_{\nu\mu,\xi\chi} - \Delta\Phi_{\nu\mu,\xi\chi} - \mathrm{Im}(\alpha\subXC\alpha\subNM^*)\right)
        e^{-\left(\bar{n} + 1/2\right)\left|\Delta\alpha_{\nu\mu,\xi\chi}\right|^2}
\end{equation}
where $\Delta X_{\nu\mu,\xi\chi}\triangleq X\subNM - X\subXC$.
From this, one can see that the fidelity has no strong dependence on the dimension:
the sum over the four indices contributes $d^4$ terms, which would cancel with
the factor in front.

\subsubsection{Errors with the target TBLS structure}

The fidelity of a gate with the target TBLS structure can now be found by substituting the
expressions for $\Delta\tilde{\Phi}\subNM(t)$ and $\Delta\alpha\subNM(t)$ obtained with
these TBLSs. We assume that the
motional mode and the phase of the LS force on each ion are chosen
to make the SDFs $\OmegaNM$ from Equation \eqref{eq3:two_ion_SDF}
zero if the states in each ion are in the same level as per Section I. We also assume that the
two beams used have the same polarization vector and intensity at each ion, so that
$\OmegaNM=-\Omega_{\mu,\nu}$. In that case, if $\ket{\nu},\ \ket{\mu}$
are in different levels, $\alpha\subNM=-\alpha_{\mu,\nu}\triangleq\alpha$,
$\tilde{\Phi}\subNM=\tilde{\Phi}_{\mu,\nu}\triangleq\tilde{\Phi}$ and $\Phi_{\mu,\nu}=\pi/2$,
and all quantities are zero if they are in the same level. Then, we obtain
\begin{equation}\label{eq5:sleepy_loop_closure_fid}
    \mathcal{F} = \frac{1}{8}\left( 3 + e^{-4(\bar{n} + 1/2)\left|\alpha\right|^2}
    + 4 \sin\tilde{\Phi}\, e^{- (\bar{n} + 1/2)\left|\alpha\right|^2} \right).
\end{equation}
This is the same expression as found in Reference \cite{ballance_high-fidelity_2017}
for monoqubits, implying that miscalibration errors are independent
of the number of qubits stored in each ion.

\subsection{Motional dephasing}\label{sec9:motional_dephasing}

We consider errors due to fluctuations in the motional mode frequency during or
between shots. These are characterized by motional Ramsey coherence times of
$78(6)\ms$ and $1.9(1)\ms$ with and without a motional echo respectively.
We assume the noise power spectral density (PSD) has a white-noise plateau and a
quasi-static component that induces shot-to-shot motional frequency variations. 
To calculate the expected errors, we treat the two spectral components separately.

The quasi-static contribution is dealt with by assuming that the mode frequency is constant
over a shot, but varies shot-to-shot according to a Gaussian distribution. This
results in a shot-to-shot detuning miscalibration $\Delta_\delta$ with an RMS
$\sqrt{\langle\Delta_\delta^2\rangle}$.
The error $\varepsilon_D(\Delta_\delta)$ due to a detuning $\Delta_\delta$ in a
single experimental shot is given in \cite{ballance_high-fidelity_2017}
using Equation \eqref{eq5:sleepy_loop_closure_fid}. The average error over many
shots with quasi-static noise is then
\begin{equation}\label{eq5:static_mot_dephasing}
    \bar{\varepsilon}_{D}=\frac{1}{\sqrt{2\pi\langle\Delta_\delta^2\rangle}}\int_{-\infty}^\infty
    e^{-\Delta_\delta^2/2 \langle\Delta_\delta^2\rangle}\varepsilon_D(\Delta_\delta) \dd\Delta_\delta
    = \frac{1 + 2K(1 + 2\bar{n})}{16K^2} \tau_g^2 \langle\Delta_\delta^2\rangle
\end{equation}
The RMS can be estimated from the Ramsey coherence time $\tau$ without a spin echo
using $\frac{1}{\tau^2} = \frac{\langle\Delta_\delta^2\rangle}{2}$,
yielding $\sqrt{\langle\Delta_\delta^2\rangle}=2\pi\times116(3)\radpersec$ and
an error of $1.14\times10^{-3}$.

The error due to the white noise spectrum is found by numerically solving the quantum
master equation with the gate Hamiltonian \eqref{eq3:full_two_gate_ham} and Lindblad
operators given by $l = \sqrt{\Gamma}a^\dag a$, where $\Gamma$ is the value
of the white noise PSD \cite{harty_high-fidelity_2013}. This is related to the spin-echo coherence time $\tau_c$ through
$\Gamma = 2/\tau_c$, yielding an error of $1.34\times10^{-3}$.

Thus, the total error due to motional dephasing is $2.48\times10^{-3}$.

A master equation simulation could also be carried out to calculate the errors due
to motional heating. However, no measurable heating of the LF rocking mode is
observed, so this error is negligible.

\subsection{Coupling to spectator mode}\label{sec:spect_mode}

Motional modes other than the target one can be weakly excited by the SDF if their
frequency is close to the beam detuning. In our case, this is true of a nearby
center-of-mass (CoM) mode at $1.60\MHz$. To mitigate its excitation, the intensity
of the SDF pulses was ramped at their start and end, using an approximately sinusoidal
shape with duration $3\us$. The sign of the detuning from the target mode was also
chosen to maximize the spectral separation to the CoM mode. The mode excitation
can then be found using the same procedure as Section I, and the error due to
this is given by the motional contributions of \eqref{eq5:sleepy_loop_closure_fid}.
Modelling the SDF in the experiment as a
single two-loop $160\us$ pulse for simplicity, the contribution to
the infidelity is found to be $\varepsilon=8.0\times10^{-3}$.

\subsection{Oscillating single-beam LS}

In equation \eqref{eq3:JJ_ham_without_phases}, a term that is independent of the
ion motion was neglected. This term acts as a time-dependent LS, which over the
duration of the gate adds a phase onto each state that depends strongly on the
phase of the beat-note between the $532\nm$ lasers. Since this phase depends on
the optical path length of each beam, which can change with small temperature
fluctuations, it is difficult to control experimentally. As such, the phase
acquired by each state is random in every shot, which induces decoherence.

Pulse shaping is also an effective method for mitigating this error,
since, intuitively, it washes out the initial phase of the beat-note. Following
\cite{ballance_high-fidelity_2017} and again considering the gate
is carried out in a single two-loop pulse as above, we find this error is of
order $10^{-6}$.

\subsection{Scattering}

Inelastic (Raman) scattering due to an off-resonant beam causes population transfer between
polyqubit states or to spectator states, while elastic (Rayleigh) scattering
imparts random phases onto the states. Intuitively, the beam and the continuum
of vacuum modes act as the two arms in a Raman transition that acts via some
excited state.

A master equation formalism for these two processes was developed in
\cite{uys_decoherence_2010}, which naturally extends to multi-level systems
as described in \cite{vazquez-brennan_four_2026}. To calculate the infidelity
due to scattering, we simulate the evolution under this master equation with
the gate Hamiltonian, using the experimental beam intensities. The scattering
error was found to be $0.04\times10^{-3}$.

\subsection{Laser intensity noise}

Noisy fluctuations in the intensity of the $532\nm$ beams induce random SBLSs,
which lead to dephasing. The polarisation set in Section II
nulls the differential SBLS within each level, so only the shift between the
\ground\ and \metastable\ states leads to dephasing. The spin-echo used in the
gate circuits mitigates this dephasing, but doesn't fully cancel it. 

\begin{figure}
    \centering
    \includegraphics{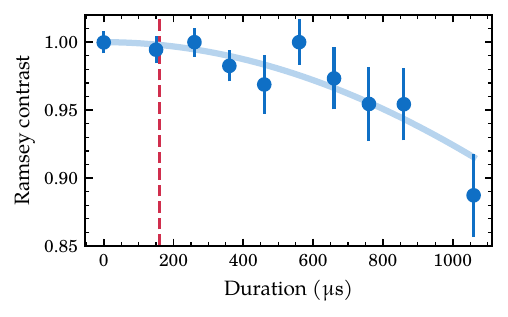}
    \caption[Loss in Ramsey contrast due to noisy light shifts from the $532\nm$ beams.]{
    Contrast for a Ramsey sequence identical to that in Figure \ref{fig:setting_polarisation},
    but on a superposition of $\{\GroundFTwoZero,\MetaFTwoZero\}$. A Gaussian fit
    to the decay is shown in light blue. The duration of both SDF pulses in the
    GHZ circuits is marked with a dashed red line.}
    \label{fig9:raman_ls_dephasing}
\end{figure}

To characterize the decoherence, we note that the SBLS acts in the same way on the full
polyqubit as it would on a monoqubit on the $\GroundFTwoZero\leftrightarrow\MetaFTwoZero$
transition. We thus use this simpler system to measure the decoherence and carry
out the Ramsey sequence of Figure \ref{fig:setting_polarisation}, scanning the
phase of the final gate to obtain a Ramsey fringe. Since this transition has a
very small magnetic field sensitivity, the only decay in contrast should be due
to noisy SBLSs. To avoid driving any SDFs, the beatnote between the $532\nm$
lasers is far detuned from any motional mode frequencies.

Figure \ref{fig9:raman_ls_dephasing} shows the resulting Ramsey
contrast decay: we observe a Gaussian drop in contrast, with a coherence
time of $3.6(4)\ms$. By relating the state fidelity $F=\frac{C+1}{2}$ to the Ramsey
contrast $C$, we can extrapolate what the drop in fidelity
would be over the two SDF pulses, whose total duration is $160\us$. The error from
this is $0.98\times10^{-3}$ per ion, which should be doubled for two ions.

\subsection{Polarization}

\begin{figure}
    \centering
    \includegraphics{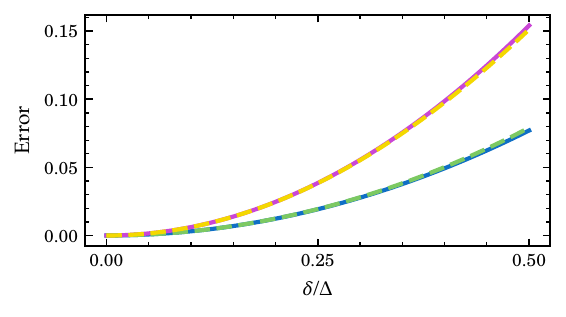}
    \caption[Simulated error due to mis-set LS in Sleepy Gates.]{Simulated
    GHZ state infidelity due to non-zero TBLS $\delta$ between states in the \metastable\
    level, normalized to the centre-of-mass TBLS $\Delta$. The
    solid blue line is the analytical estimate \eqref{eqsup:pol_error} for the
    error in a two-loop gate and the dashed green line is a full numerical
    calculation. The solid purple and dashed yellow lines are the same, but for
    a one-loop gate.
    }\label{fig5:polarisation}
\end{figure}

If the polarization of the gate lasers is not correctly set, the differential
TBLSs from Figure \begin{NoHyper}\ref{fig_1}\end{NoHyper}(b) in the main text will not be zero, which will cause
coherent errors. These will be a combination of single- and two-ion errors, though the
former are neglected since they can be eliminated using virtual rotations.

If the beam geometry is as assumed in the main text (the beams have the
same phase, intensity and polarization vector at each ion) the fidelity of the
resulting GHZ state can be calculated analytically. Since
the differential TBLS on the \ground\ states is always negligible, as
shown in Figure \begin{NoHyper}\ref{fig_1}\end{NoHyper}(e) of the main text, we only consider a differential TBLS $\delta$ between the
\metastable\ states. Then, if the center-of-mass TBLS between the levels is $\Delta$ and we
use the spin-echo sequence from Figure \begin{NoHyper}\ref{fig_5}\end{NoHyper} in the main text,
the error can be shown to be \cite{vazquez-brennan_four_2026}
\begin{equation}\label{eqsup:pol_error}
    \varepsilon \approx \frac{\pi}{32}\frac{\delta^2}{\Delta^2}
\end{equation}
as shown in Figure \ref{fig5:polarisation}.

The ratio $\delta/\Delta$ is difficult to estimate from the SDF experiments of
Figure \ref{fig:setting_polarisation}, since the motional excitation of the
\metastable\ pair of states is very small. Nonetheless, since the largest
ratio in Figure \begin{NoHyper}\ref{fig_1}\end{NoHyper}(e) of the main text is $|\delta/\Delta| \sim 0.04$, it is reasonable to bound
the TBLS ratio to $|\delta/\Delta| \leq 0.01$ after the polarisation is set according
to the method in Section II. In this case, the error would be
$\varepsilon < 10^{-5}$. In general, polarization errors when using these states
only become meaningful for very specific beam polarizations \cite{vazquez-brennan_four_2026}.

\subsection{Magnetic field noise}

Since the magnetic field sensitivity of the \MetaFOneZero\ state differs significantly
to that of the other polyqubit states, transitions involving this state are magnetically
sensitive. Thus, magnetic field noise can induce decoherence on the GHZ states.

\begin{figure}
    \centering
    \includegraphics{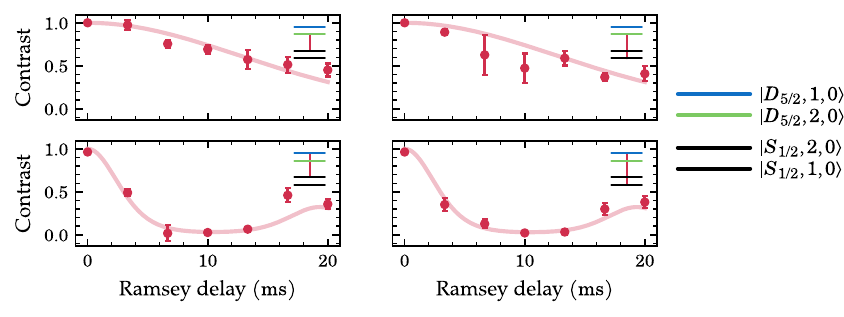}
    \caption[Ramsey contrast measurements used to extract the magnetic field noise
    and laser frequency noise PSD.]{Ramsey contrast decay for each transition in the encoding. The
    transition is indicated by the inset in each pane, referenced to the states
    on the right. The \metastable\ level states are colored in the insets,
    with the high- and low-sensitivity states (\MetaFOneZero, \MetaFTwoZero) in 
    blue and green, respectively. The light-colored traces are simulations with laser
    frequency and magnetic field noise, measured using the procedure described in
    the text. The laser frequency noise is extracted using the data from the
    two magnetically-insensitive transitions (top), while the magnetic field
    noise is extracted from the decay of the $\GroundFOneZero\leftrightarrow\MetaFOneZero$
    transition (bottom right).}
    \label{fig8:contrast_decays}
\end{figure}

We perform Ramsey experiments (without a spin-echo) on each transition to extract
the Ramsey contrast as a function of Ramsey delay, shown in Figure \ref{fig8:contrast_decays}.
The spectrum of the magnetic field fluctuations, as well as frequency noise in
the $1762\nm$ laser, can be extracted from these decays.

The contrast in the two field-insensitive transitions display a small, Gaussian
decay that we associate with slow frequency noise in the $1762\nm$ laser. We
expect its spectrum to be quasi-static, so that the laser frequency varies shot-to-shot
but remains constant over each shot. The spin-echo in the GHZ circuits should thus
cancel this noise, but we take it into account to separate it from the decay due
to the magnetic field noise in the remaining two transitions. The RMS of these
frequency fluctuations was found to be $17.8(10)\Hz$.

The contrasts in the remaining two magnetically sensitive transitions display a sharp
drop, with a revival at Ramsey durations of $\sim20\ms$, suggesting noise spurs
at $50\Hz$ and its multiples due to the mains power.
To extract their RMS amplitudes, the \texttt{filter\_functions}
Python software package \cite{hangleiter_filter_functions_2021,hangleiter_filter-function_2021} was used to
calculate the contrast decays under a PSD containing the spurs and the laser frequency
fluctuations together, considered as independent noise sources. The spurs were
modelled using Lorentzian line shapes
with a FWHM of $1\Hz$. For numerical stability, the laser frequency noise was
assumed to have an exponentially decaying autocorrelation, with a correlation time
$\tau_c=100\ms$ far exceeding the duration of the gate circuits. The contrast decay of the
$\GroundFOneZero\leftrightarrow\MetaFOneZero$ transition can thus be calculated
as a function of the spurs' RMS values, which are then fitted to the measured decay.
It was found that components at $50\Hz$ and
$100\Hz$ were sufficient to yield a good fit, which gave fit values $\sqrt{\langle \delta B_{50}^2 \rangle}=0.22(2)\mG$
and $\sqrt{\langle \delta B_{100}^2 \rangle}=0.1(2)\mG$. Using these values to
calculate the decay on the $\GroundFTwoZero\leftrightarrow\MetaFOneZero$ transition
gives good agreement with its measured decay.

With this noise spectrum, the drop in fidelity on the full GHZ circuits can be
calculated. A filter function formalism was used considering just the spin-echo gates in the
circuit and the polyqubit initialized in an even superposition of states,
since the LS pulses commute with the magnetic field noise. Furthermore, for simplicity,
only one ion was considered in the calculations, since the noise Hamiltonian is
single-ion, although the noise is correlated across the two ions. The error at the
gate duration considering both ions is $0.52\times10^{-3}$.

\subsection{Single-ion operations}\label{sec:single_ion_errors}

\begin{figure}
    \centering
    \includegraphics{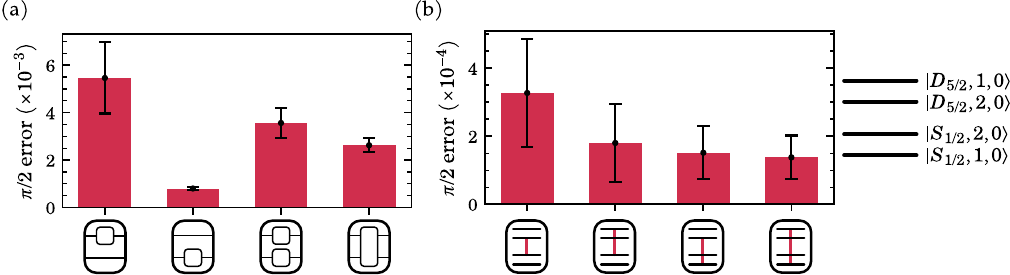}
    \caption[Single-ion gate errors]{(a) Error per $\pi/2$ pulse in polyqubit
    gates, measured with different RBM experiments, indicated by the circuit diagrams
    under each axis tick. These experiments applied sequences of single-qubit Clifford gates on
    just one qubit or on both simultaneously, or they applied sequences of full
    two-qubit Clifford gates.
    The error per $\pi/2$ pulse was calculated by dividing the measured error per
    Clifford by the average number of pulses per gate. (b) Error per $\pi/2$ pulse measured
    with RBM when driving a qubit defined by the transition indicated under each
    axis tick. The states are labelled according to the inset (right). These
    experiments used a single $\pi/2$ pulse per Clifford on average.}\label{fig:single_ion}
\end{figure}

The gate circuits from Figure \begin{NoHyper}\ref{fig_5}\end{NoHyper} in the main text contain many single-ion operations,
whose error can be measured using randomized benchmarking (RBM) \cite{magesan_scalable_2011}.
Various RBM experiments were carried out, with
sequences of single-qubit Clifford gates on just one qubit; sequences of single-qubit
Clifford gates on both qubits in parallel; and sequences of single- and two-qubit Clifford gates. To
ensure that all polyqubit states were populated in every sequence, the two qubits
were placed in an even superposition of all states at the start of each sequence,
which was undone at the end. Each Clifford gate was implemented with a sequence of $\pi/2$ pulses on various
transitions. On average, single- and two-qubit Clifford gates required $2$ and
$8.6$ pulses, respectively. From this, the average error per $\pi/2$ pulse in each
sequence can be obtained, which is plotted in Figure \ref{fig:single_ion} alongside the error per
$\pi/2$ pulse obtained from RBM on each polyqubit transition individually. The
error per $\pi/2$ pulse in polyqubit gates is much higher than
the error when driving individual transitions, which
has not been observed in other multi-level systems \cite{ringbauer_universal_2022}.

We believe that this additional error arises because the set of transitions used
in the experiment form a closed loop.
Small detuning miscalibrations on each transition then lead to coherent errors
on each gate, whose magnitude depends on \textit{when} the gate is implemented in the
algorithm -- the errors are non-Markovian \cite{pollock_non-markovian_2018}. These
only appear when the allowed transitions form a loop, as is the case in the experiment.
We briefly discuss them here and refer the reader to \cite{vazquez-brennan_four_2026}
for details.

First, we consider frequency miscalibrations in a regular monoqubit, where
non-Markovian errors are absent. In the interaction
frame with respect the atomic states, a pulse from a laser detuned from the transition by $\delta$
implements a Hamiltonian $H = \hbar \frac{\Omega}{2}\, e^{-i (\delta t - \phi)} \sigma_+ + h.c.$
where $\Omega$ is the Rabi frequency, $\phi$ is the phase of the laser and
$\sigma_+ := \ketbra{1}{0}$. The resulting propagator between times $t_i$ and $t_f$ is
\begin{equation}
    U(t_f:t_i) = R_z\left(\delta t_f\right) R_{\hat{\mathbf{n}}}\left( \tilde{\Omega}\tau \right)
        R_z\left( -\delta t_i \right)
\end{equation}
where $\tau:=t_f - t_i$ and $\tilde{\Omega} := \sqrt{\Omega^2 + \delta^2}$. The
detuning has two effects: it tilts the rotation axis $\hat{\mathbf{n}}$
in the rotation $R_{\hat{\mathbf{n}}}(\theta) := \exp\left( -i \frac{\theta}{2} \boldsymbol{\sigma} \cdot \hat{\mathbf{n}} \right)$
away from the equatorial plane, where $\boldsymbol{\sigma}$ is a vector of Pauli
matrices; and it adds additional $z$-rotations that depend
on the absolute time at which the pulse starts and ends. The latter appear to
lead to non-Markovian errors. However, in a sequence of pulses, the diagonal $z$-rotations
of neighboring pulses partially cancel, leaving only $z$-rotations that depend on
the duration of each pulse and thus induce Markovian errors.

Similar diagonal rotations
also appear in multi-level systems with detuning errors. A procedure similar
to the above allows for them to partially cancel as in monoqubits, reducing the
errors to Markovian ones, but only if the allowed transitions do not form a loop.
Otherwise, the procedure fails and diagonal gates that depend on the absolute time
remain. Thus, the error induced by a detuning miscalibration can be considerably
larger when the transitions form a loop than when they don't: in the latter, the
phase offsets induced by the detuning are proportional to the duration of the
gate, which can be orders of magnitude smaller than the time elapsed from the start of
the experiment.

A method for eliminating these errors by modifying the phase of every laser pulse
was also proposed in Reference \cite{vazquez-brennan_four_2026}. While this was
not known at the time of data acquisition, the phase correction described in
Section III was designed to compensate for frequency miscalibrations and
thus could correct for the non-Markovian errors. In that case, the
error of the single-ion gates in the GHZ experiments would be much lower than that
measured in the RBM experiments, and would approach the sum of the
individual $\pi/2$-pulse errors that constitute each gate.

Thus, the error due to intra-ion gates quoted in Table I of the main text is calculated using
the results from RBM on individual transitions. In the circuit that generates a four-qubit
GHZ state (ignoring the analysis gates) there are $4$ $R_y\left(\pm\pi/2\right)$ gates
(per ion) and one $R_x(\pi)$ gate on the rightmost qubit. These require $2$ and $4$
$\pi/2$ pulses each, respectively. The $\GroundFTwoZero\leftrightarrow\MetaFTwoZero$
and $\GroundFOneZero\leftrightarrow\MetaFOneZero$ transitions are driven four times
each, and the remaining two are driven twice each. The total error considering
both ions is $5\times10^{-3}$. On top of this, we quote the error from the imperfect
phase correction of Section III, which we expect to include any remaining non-Markovian error
contributions.

The single-ion operation error calculated using the polyqubit RBM results, which
would include the remaining uncorrected non-Markovian errors, is $47.2\times10^{-3}$.


\section{V. More than two qubits per ion}

We briefly discuss the feasibility of finding atomic states that can implement
the proposed gate scheme with more than two qubits per ion, focusing on $3$ qubits.
This requires the identification of two sets of $4$ states that experience
the same TBLS. While a natural choice for this would be to split
the states evenly across the \ground\ and \metastable\ levels, this alone is not
sufficient, because most sets of states within each level observe significant differential shifts.

It may be feasible to find such a set in the \metastable\ level of ions with
hyperfine structure, due to the many states available and intermediate-field effects.
For example, at the experimental quantization field, the $\AtomicStateMeta{3}{-1}$
and $\AtomicStateMeta{4}{1}$ states in \Ba\ experience similar TBLSs to the \MetaFOneZero\
and \MetaFTwoZero\ used in the main text. While no attempt was made to find an
optimal polarization and quantization field that makes their TBLSs exactly equal,
it is likely that such optimal parameters exist.

However, while the states in the \ground\ level naturally split up into pairs of
states with similar TBLSs (e.g. $\{\GroundFOneZero,\GroundFTwoZero\}$,
$\{\AtomicStateReducedGround{1}{+1}, \AtomicStateReducedGround{2}{-1}\}$)
the TBLS observed by each pair is different. Sets of more than two states thus
do not exhibit the same TBLS. Nonetheless, it may be possible to
use techniques to mitigate the differences between the pairs. Firstly, the differential TBLS
between the pairs above becomes smaller with larger nuclear spins, such as those in
$^{43}\mathrm{Ca}^+$ or $^{87}\mathrm{Sr}^{+}$. However, the differences
are not nulled, leaving residual errors that may be too large to be acceptable.
Alternatively, we can use the fact that the magnitude of the TBLS is inversely
proportional to the detuning between the beams and the dipole transitions they
off-resonantly couple to. Thus, if we choose beams whose
frequency is much closer to the $\metastable\leftrightarrow\Pthreehalf$ transition
than to the $S\leftrightarrow P$ transitions, the TBLSs on the \ground\ level states,
and thus the \textit{difference} between them, will be much smaller than those in
the \metastable\ level. This idea was used in reference \cite{hrmo_native_2023}
in the context of qudit gates (although there the laser was tuned close to the
$\ground\leftrightarrow\Ponehalf$ transition to minimise the differential TBLS on the
\metastable\ level states). Because the frequency difference between the transitions
from the \ground\ and \metastable\ levels to the $P$ levels is particularly small
in \BaNoIsotope, this species is likely not best suited to this scheme. Finally,
it may be possible to use multiple beams at different frequencies to null
the differential LS in the \ground\ level, at the cost of experimental complexity.
Techniques like these may lighten the burden of finding states in the \ground\ level
that natively exhibit the desired atomic properties.

Finally, if it is still not possible to engineer the correct LS structure, echo
sequences such as those discussed in \cite{kamenskikh_analysis_2026} can be 
used to generate a pure two-qubit gate.

\smbibitem [{\citenamefont {Leibfried}\ \emph {et~al.}(2003)\citenamefont
  {Leibfried}, \citenamefont {DeMarco}, \citenamefont {Meyer}, \citenamefont
  {Lucas}, \citenamefont {Barrett}, \citenamefont {Britton}, \citenamefont
  {Itano}, \citenamefont {Jelenković}, \citenamefont {Langer}, \citenamefont
  {Rosenband},\ and\ \citenamefont {Wineland}}]{leibfried_experimental_2003}%
  \BibitemOpen
  \bibfield  {author} {\bibinfo {author} {\bibfnamefont {D.}~\bibnamefont
  {Leibfried}}, \bibinfo {author} {\bibfnamefont {B.}~\bibnamefont {DeMarco}},
  \bibinfo {author} {\bibfnamefont {V.}~\bibnamefont {Meyer}}, \bibinfo
  {author} {\bibfnamefont {D.}~\bibnamefont {Lucas}}, \bibinfo {author}
  {\bibfnamefont {M.}~\bibnamefont {Barrett}}, \bibinfo {author} {\bibfnamefont
  {J.}~\bibnamefont {Britton}}, \bibinfo {author} {\bibfnamefont {W.~M.}\
  \bibnamefont {Itano}}, \bibinfo {author} {\bibfnamefont {B.}~\bibnamefont
  {Jelenković}}, \bibinfo {author} {\bibfnamefont {C.}~\bibnamefont {Langer}},
  \bibinfo {author} {\bibfnamefont {T.}~\bibnamefont {Rosenband}},\ and\
  \bibinfo {author} {\bibfnamefont {D.~J.}\ \bibnamefont {Wineland}},\ }\href
  {https://doi.org/10.1038/nature01492} {\bibfield  {journal} {\bibinfo
  {journal} {Nature}\ }\textbf {\bibinfo {volume} {422}},\ \bibinfo {pages}
  {412} (\bibinfo {year} {2003})}\BibitemShut {NoStop}%
\smbibitem [{\citenamefont {Ballance}(2017)}]{ballance_high-fidelity_2017}%
  \BibitemOpen
  \bibfield  {author} {\bibinfo {author} {\bibfnamefont {C.~J.}\ \bibnamefont
  {Ballance}},\ }\href {https://doi.org/10.1007/978-3-319-68216-7} {\emph
  {\bibinfo {title} {High-{Fidelity} {Quantum} {Logic} in {Ca}+}}},\ Springer
  {Theses}\ (\bibinfo  {publisher} {Springer International Publishing},\
  \bibinfo {address} {Cham},\ \bibinfo {year} {2017})\BibitemShut {NoStop}%
\smbibitem [{\citenamefont {Schäfer}(2020)}]{schafer_fast_2020}%
  \BibitemOpen
  \bibfield  {author} {\bibinfo {author} {\bibfnamefont {V.~M.}\ \bibnamefont
  {Schäfer}},\ }\href {https://doi.org/10.1007/978-3-030-40285-3} {\emph
  {\bibinfo {title} {Fast {Gates} and {Mixed}-{Species} {Entanglement} with
  {Trapped} {Ions}}}},\ Springer {Theses}\ (\bibinfo  {publisher} {Springer
  International Publishing},\ \bibinfo {address} {Cham},\ \bibinfo {year}
  {2020})\BibitemShut {NoStop}%
\smbibitem [{\citenamefont {Sawyer}\ and\ \citenamefont
  {Brown}(2021)}]{sawyer_wavelength-insensitive_2021}%
  \BibitemOpen
  \bibfield  {author} {\bibinfo {author} {\bibfnamefont {B.~C.}\ \bibnamefont
  {Sawyer}}\ and\ \bibinfo {author} {\bibfnamefont {K.~R.}\ \bibnamefont
  {Brown}},\ }\href {https://doi.org/10.1103/PhysRevA.103.022427} {\bibfield
  {journal} {\bibinfo  {journal} {Physical Review A}\ }\textbf {\bibinfo
  {volume} {103}},\ \bibinfo {pages} {022427} (\bibinfo {year}
  {2021})}\BibitemShut {NoStop}%
\smbibitem [{\citenamefont {Kamenskikh}\ \emph {et~al.}(2026)\citenamefont
  {Kamenskikh}, \citenamefont {Semenin}, \citenamefont {Zalivako},
  \citenamefont {Smirnov}, \citenamefont {Semerikov}, \citenamefont
  {Khabarova},\ and\ \citenamefont {Kolachevsky}}]{kamenskikh_analysis_2026}%
  \BibitemOpen
  \bibfield  {author} {\bibinfo {author} {\bibfnamefont {P.~A.}\ \bibnamefont
  {Kamenskikh}}, \bibinfo {author} {\bibfnamefont {N.~V.}\ \bibnamefont
  {Semenin}}, \bibinfo {author} {\bibfnamefont {I.~V.}\ \bibnamefont
  {Zalivako}}, \bibinfo {author} {\bibfnamefont {V.~N.}\ \bibnamefont
  {Smirnov}}, \bibinfo {author} {\bibfnamefont {I.~A.}\ \bibnamefont
  {Semerikov}}, \bibinfo {author} {\bibfnamefont {K.~Y.}\ \bibnamefont
  {Khabarova}},\ and\ \bibinfo {author} {\bibfnamefont {N.~N.}\ \bibnamefont
  {Kolachevsky}},\ }\href {https://doi.org/10.1103/sxrf-1h7v} {\bibfield
  {journal} {\bibinfo  {journal} {Physical Review A}\ }\textbf {\bibinfo
  {volume} {114}},\ \bibinfo {pages} {012458} (\bibinfo {year}
  {2026})}\BibitemShut {NoStop}%
\smbibitem [{\citenamefont {James}\ and\ \citenamefont
  {Jerke}(2007)}]{james_effective_2007}%
  \BibitemOpen
  \bibfield  {author} {\bibinfo {author} {\bibfnamefont {D.~F.~V.}\
  \bibnamefont {James}}\ and\ \bibinfo {author} {\bibfnamefont
  {J.}~\bibnamefont {Jerke}},\ }\href {https://doi.org/10.1139/P07-060}
  {\bibfield  {journal} {\bibinfo  {journal} {Canadian Journal of Physics}\
  }\textbf {\bibinfo {volume} {85}},\ \bibinfo {pages} {625} (\bibinfo {year}
  {2007})},\ \bibinfo {note} {arXiv:0706.1090 [quant-ph]}\BibitemShut {NoStop}%
\smbibitem [{\citenamefont {Blanes}\ \emph {et~al.}(2009)\citenamefont {Blanes},
  \citenamefont {Casas}, \citenamefont {Oteo},\ and\ \citenamefont
  {Ros}}]{blanes_magnus_2009}%
  \BibitemOpen
  \bibfield  {author} {\bibinfo {author} {\bibfnamefont {S.}~\bibnamefont
  {Blanes}}, \bibinfo {author} {\bibfnamefont {F.}~\bibnamefont {Casas}},
  \bibinfo {author} {\bibfnamefont {J.~A.}\ \bibnamefont {Oteo}},\ and\
  \bibinfo {author} {\bibfnamefont {J.}~\bibnamefont {Ros}},\ }\href
  {https://doi.org/10.1016/j.physrep.2008.11.001} {\bibfield  {journal}
  {\bibinfo  {journal} {Physics Reports}\ }\textbf {\bibinfo {volume} {470}},\
  \bibinfo {pages} {151} (\bibinfo {year} {2009})},\ \bibinfo {note}
  {arXiv:0810.5488 [math-ph]}\BibitemShut {NoStop}%
\smbibitem [{\citenamefont {Vazquez-Brennan}(2026)}]{vazquez-brennan_four_2026}%
  \BibitemOpen
  \bibfield  {author} {\bibinfo {author} {\bibfnamefont {A.}~\bibnamefont
  {Vazquez-Brennan}},\ }\emph {\bibinfo {title} {Four qubits in two ions:
  demonstrating a universal gate set with polyqubits}},\ \href
  {https://doi.org/10.5287/ora-v0ryywq9o} {Ph.D. thesis},\ \bibinfo  {school}
  {University of Oxford} (\bibinfo {year} {2026})\BibitemShut {NoStop}%
\smbibitem [{\citenamefont {Harty}(2013)}]{harty_high-fidelity_2013}%
  \BibitemOpen
  \bibfield  {author} {\bibinfo {author} {\bibfnamefont {T.~P.}\ \bibnamefont
  {Harty}},\ }\emph {\bibinfo {title} {High-{Fidelity} {Microwave}-{Driven}
  {Quantum} {Logic} in {Intermediate}-{Field} {43Ca}+}},\ \href
  {https://ora.ox.ac.uk/objects/uuid:55264c2d-bb42-4439-bf49-731b9f66de74/files/m6b523c54cddbffb9393e8a7c62d4f5a3}
  {Ph.D. thesis},\ \bibinfo  {school} {University of Oxford} (\bibinfo {year}
  {2013})\BibitemShut {NoStop}%
\smbibitem [{\citenamefont {Uys}\ \emph {et~al.}(2010)\citenamefont {Uys},
  \citenamefont {Biercuk}, \citenamefont {VanDevender}, \citenamefont
  {Ospelkaus}, \citenamefont {Meiser}, \citenamefont {Ozeri},\ and\
  \citenamefont {Bollinger}}]{uys_decoherence_2010}%
  \BibitemOpen
  \bibfield  {author} {\bibinfo {author} {\bibfnamefont {H.}~\bibnamefont
  {Uys}}, \bibinfo {author} {\bibfnamefont {M.~J.}\ \bibnamefont {Biercuk}},
  \bibinfo {author} {\bibfnamefont {A.~P.}\ \bibnamefont {VanDevender}},
  \bibinfo {author} {\bibfnamefont {C.}~\bibnamefont {Ospelkaus}}, \bibinfo
  {author} {\bibfnamefont {D.}~\bibnamefont {Meiser}}, \bibinfo {author}
  {\bibfnamefont {R.}~\bibnamefont {Ozeri}},\ and\ \bibinfo {author}
  {\bibfnamefont {J.~J.}\ \bibnamefont {Bollinger}},\ }\href
  {https://doi.org/10.1103/PhysRevLett.105.200401} {\bibfield  {journal}
  {\bibinfo  {journal} {Physical Review Letters}\ }\textbf {\bibinfo {volume}
  {105}},\ \bibinfo {pages} {200401} (\bibinfo {year} {2010})}\BibitemShut
  {NoStop}%
\smbibitem [{\citenamefont {Hangleiter}\ \emph
  {et~al.}(2021{\natexlab{a}})\citenamefont {Hangleiter}, \citenamefont
  {Cerfontaine},\ and\ \citenamefont
  {Bluhm}}]{hangleiter_filter_functions_2021}%
  \BibitemOpen
  \bibfield  {author} {\bibinfo {author} {\bibfnamefont {T.}~\bibnamefont
  {Hangleiter}}, \bibinfo {author} {\bibfnamefont {P.}~\bibnamefont
  {Cerfontaine}},\ and\ \bibinfo {author} {\bibfnamefont {H.}~\bibnamefont
  {Bluhm}},\ }\href {https://doi.org/10.5281/zenodo.17681855} {\bibinfo {title}
  {filter\_functions: {A} package for efficient numerical calculation of
  generalized filter functions to describe the effect of noise on quantum gate
  operations}} (\bibinfo {year} {2021}{\natexlab{a}})\BibitemShut {NoStop}%
\smbibitem [{\citenamefont {Hangleiter}\ \emph
  {et~al.}(2021{\natexlab{b}})\citenamefont {Hangleiter}, \citenamefont
  {Cerfontaine},\ and\ \citenamefont
  {Bluhm}}]{hangleiter_filter-function_2021}%
  \BibitemOpen
  \bibfield  {author} {\bibinfo {author} {\bibfnamefont {T.}~\bibnamefont
  {Hangleiter}}, \bibinfo {author} {\bibfnamefont {P.}~\bibnamefont
  {Cerfontaine}},\ and\ \bibinfo {author} {\bibfnamefont {H.}~\bibnamefont
  {Bluhm}},\ }\href {https://doi.org/10.1103/PhysRevResearch.3.043047}
  {\bibfield  {journal} {\bibinfo  {journal} {Physical Review Research}\
  }\textbf {\bibinfo {volume} {3}},\ \bibinfo {pages} {043047} (\bibinfo {year}
  {2021}{\natexlab{b}})}\BibitemShut {NoStop}%
\smbibitem [{\citenamefont {Magesan}\ \emph {et~al.}(2011)\citenamefont
  {Magesan}, \citenamefont {Gambetta},\ and\ \citenamefont
  {Emerson}}]{magesan_scalable_2011}%
  \BibitemOpen
  \bibfield  {author} {\bibinfo {author} {\bibfnamefont {E.}~\bibnamefont
  {Magesan}}, \bibinfo {author} {\bibfnamefont {J.~M.}\ \bibnamefont
  {Gambetta}},\ and\ \bibinfo {author} {\bibfnamefont {J.}~\bibnamefont
  {Emerson}},\ }\href {https://doi.org/10.1103/PhysRevLett.106.180504}
  {\bibfield  {journal} {\bibinfo  {journal} {Physical Review Letters}\
  }\textbf {\bibinfo {volume} {106}},\ \bibinfo {pages} {180504} (\bibinfo
  {year} {2011})}\BibitemShut {NoStop}%
\smbibitem [{\citenamefont {Ringbauer}\ \emph {et~al.}(2022)\citenamefont
  {Ringbauer}, \citenamefont {Meth}, \citenamefont {Postler}, \citenamefont
  {Stricker}, \citenamefont {Blatt}, \citenamefont {Schindler},\ and\
  \citenamefont {Monz}}]{ringbauer_universal_2022}%
  \BibitemOpen
  \bibfield  {author} {\bibinfo {author} {\bibfnamefont {M.}~\bibnamefont
  {Ringbauer}}, \bibinfo {author} {\bibfnamefont {M.}~\bibnamefont {Meth}},
  \bibinfo {author} {\bibfnamefont {L.}~\bibnamefont {Postler}}, \bibinfo
  {author} {\bibfnamefont {R.}~\bibnamefont {Stricker}}, \bibinfo {author}
  {\bibfnamefont {R.}~\bibnamefont {Blatt}}, \bibinfo {author} {\bibfnamefont
  {P.}~\bibnamefont {Schindler}},\ and\ \bibinfo {author} {\bibfnamefont
  {T.}~\bibnamefont {Monz}},\ }\href
  {https://doi.org/10.1038/s41567-022-01658-0} {\bibfield  {journal} {\bibinfo
  {journal} {Nature Physics}\ }\textbf {\bibinfo {volume} {18}},\ \bibinfo
  {pages} {1053} (\bibinfo {year} {2022})}\BibitemShut {NoStop}%
\smbibitem [{\citenamefont {Pollock}\ \emph {et~al.}(2018)\citenamefont
  {Pollock}, \citenamefont {Rodríguez-Rosario}, \citenamefont {Frauenheim},
  \citenamefont {Paternostro},\ and\ \citenamefont
  {Modi}}]{pollock_non-markovian_2018}%
  \BibitemOpen
  \bibfield  {author} {\bibinfo {author} {\bibfnamefont {F.~A.}\ \bibnamefont
  {Pollock}}, \bibinfo {author} {\bibfnamefont {C.}~\bibnamefont
  {Rodríguez-Rosario}}, \bibinfo {author} {\bibfnamefont {T.}~\bibnamefont
  {Frauenheim}}, \bibinfo {author} {\bibfnamefont {M.}~\bibnamefont
  {Paternostro}},\ and\ \bibinfo {author} {\bibfnamefont {K.}~\bibnamefont
  {Modi}},\ }\href {https://doi.org/10.1103/PhysRevA.97.012127} {\bibfield
  {journal} {\bibinfo  {journal} {Physical Review A}\ }\textbf {\bibinfo
  {volume} {97}},\ \bibinfo {pages} {012127} (\bibinfo {year}
  {2018})}\BibitemShut {NoStop}%
\smbibitem [{\citenamefont {Hrmo}\ \emph {et~al.}(2023)\citenamefont {Hrmo},
  \citenamefont {Wilhelm}, \citenamefont {Gerster}, \citenamefont {van Mourik},
  \citenamefont {Huber}, \citenamefont {Blatt}, \citenamefont {Schindler},
  \citenamefont {Monz},\ and\ \citenamefont {Ringbauer}}]{hrmo_native_2023}%
  \BibitemOpen
  \bibfield  {author} {\bibinfo {author} {\bibfnamefont {P.}~\bibnamefont
  {Hrmo}}, \bibinfo {author} {\bibfnamefont {B.}~\bibnamefont {Wilhelm}},
  \bibinfo {author} {\bibfnamefont {L.}~\bibnamefont {Gerster}}, \bibinfo
  {author} {\bibfnamefont {M.~W.}\ \bibnamefont {van Mourik}}, \bibinfo
  {author} {\bibfnamefont {M.}~\bibnamefont {Huber}}, \bibinfo {author}
  {\bibfnamefont {R.}~\bibnamefont {Blatt}}, \bibinfo {author} {\bibfnamefont
  {P.}~\bibnamefont {Schindler}}, \bibinfo {author} {\bibfnamefont
  {T.}~\bibnamefont {Monz}},\ and\ \bibinfo {author} {\bibfnamefont
  {M.}~\bibnamefont {Ringbauer}},\ }\href
  {https://doi.org/10.1038/s41467-023-37375-2} {\bibfield  {journal} {\bibinfo
  {journal} {Nature Communications}\ }\textbf {\bibinfo {volume} {14}},\
  \bibinfo {pages} {2242} (\bibinfo {year} {2023})},\ \bibinfo {note}
  {publisher: Nature Publishing Group}\BibitemShut {NoStop}%
\printsmbibliography

\end{document}